\documentclass[conference]{IEEEtran}
\IEEEoverridecommandlockouts
\usepackage{cite}
\usepackage{amsmath,amssymb,amsfonts,amsthm,mathtools}

\usepackage{graphicx}
\usepackage{booktabs,array,multirow,tabularx}
\usepackage[ruled,linesnumbered,lined]{algorithm2e}
\usepackage{url,placeins}
\usepackage[table]{xcolor}
\usepackage[hidelinks]{hyperref}
\hypersetup{pdftitle={MergePipe: A Budget-Aware Data Management System for Scalable LLM Merging},pdfauthor={Yuanyi Wang et al.}}
\providecommand{\citep}{\cite}
\providecommand{\citet}{\cite}

\theoremstyle{definition}
\newtheorem{mpdefinition}{Definition}[section]
\SetAlgoCaptionSeparator{:}
\SetAlFnt{\small}
\SetAlCapFnt{\small}
\SetAlCapNameFnt{\small\bfseries}
\SetAlgoNlRelativeSize{-1}
\SetNlSty{textbf}{}{}
\SetKwFor{For}{for}{do}{end}
\SetKwIF{If}{ElseIf}{Else}{if}{then}{else if}{else}{end}
\SetKwBlock{Begin}{begin}{end}

\definecolor{ruleNavy}{RGB}{8,35,81}
\definecolor{qualityGain}{RGB}{0,120,50}
\definecolor{qualityLoss}{RGB}{190,30,40}
\definecolor{qualityShade}{RGB}{239,245,251}
\definecolor{qualityBase}{RGB}{230,235,241}
\graphicspath{{figures/}}
\begin{document}
\title{MergePipe: A Budget-Aware Data Management System for Scalable LLM Merging}
\author{\IEEEauthorblockN{\fontsize{10}{12}\selectfont Yuanyi Wang\textsuperscript{1,*}, Guanghao Zhu\textsuperscript{1,*}, Yanggan Gu\textsuperscript{1}, Su Lu\textsuperscript{1}, Yifan Yang\textsuperscript{1}, Xijun Xiang\textsuperscript{2}, Xuhuan Li\textsuperscript{3},\\
Kunxi Li\textsuperscript{4}, Zihao Wang\textsuperscript{5},
Zhaoyi Yan\textsuperscript{2}, Congkai Xie\textsuperscript{2}, Jianmin Wu\textsuperscript{1,6}, Hongxia Yang\textsuperscript{1,2,6,\ensuremath{\dagger}}}
\IEEEauthorblockA{\fontsize{10}{12}\selectfont\textsuperscript{1}The Hong Kong Polytechnic University\quad\textsuperscript{2}InfiX.ai\quad\textsuperscript{3}Tsinghua University\quad\textsuperscript{4}Zhejiang University\\
\textsuperscript{5}The Chinese University of Hong Kong\quad\textsuperscript{6}Research Institute of Generative Artificial Intelligence}
\IEEEauthorblockA{\fontsize{10}{12}\selectfont\{yuan-yi.wang, guanghao663.zhu, yang-gan.gu, comp-su.lu, yi-fan.yang\}@connect.polyu.hk\\
\{jianmin.wu, hongxia.yang\}@polyu.edu.hk, xijun.xiang@infix.io, li-xh25@mails.tsinghua.edu.cn\\
kunxili@zju.edu.cn, hetailang0.o@gmail.com,
yanzhaoyi@outlook.com, xiecongkai@infix-ai.com}
\thanks{\textsuperscript{*}Yuanyi Wang and Guanghao Zhu contributed equally to this work.}
\thanks{\textsuperscript{\ensuremath{\dagger}}Corresponding author: Hongxia Yang (hongxia.yang@polyu.edu.hk).}}
\maketitle
\begin{abstract}
Large language model (LLM) merging has become a key technique in modern LLM development pipelines, enabling the integration of multiple task- or domain-specific expert models without retraining. However, as the number of experts grows, existing merging implementations treat model parameters as unstructured files and execute merges in a stateless, one-shot manner, leading to excessive I/O, redundant parameter scans, and poor scalability. In this paper, we present \textbf{MergePipe}, a data management system for scalable LLM merging. MergePipe is the first system that treats LLM merging as a data management and execution problem, and introduces a catalog-driven abstraction over model parameters, merge plans, and execution lineage. At its core, MergePipe employs a cost-aware planner that explicitly models expert parameter I/O and enforces user-specified I/O budgets, followed by an execution engine that materializes complete merged checkpoints with replayable manifests. Our key insight is that while base model reads and output writes are unavoidable, expert parameter reads dominate merge cost and constitute the primary controllable optimization target. By making expert access budget-aware throughout planning and execution, MergePipe reduces repeated full-expert scans. On real-world foundation-model checkpoints with growing pools of specialized experts, MergePipe reduces expert reads by up to $78.7\%$ under a 25\% I/O budget and achieves a $6.86\times$ end-to-end speedup when repeated merges reuse operator preparation. Across eight benchmarks, dense and sparse merges remain competitive at about one-quarter expert access and can outperform full-read merging. Our system is available at \url{https://github.com/wyy-code/mergepipe}.
\end{abstract}
\begin{figure*}[t]
  \centering
  \includegraphics[width=\textwidth]{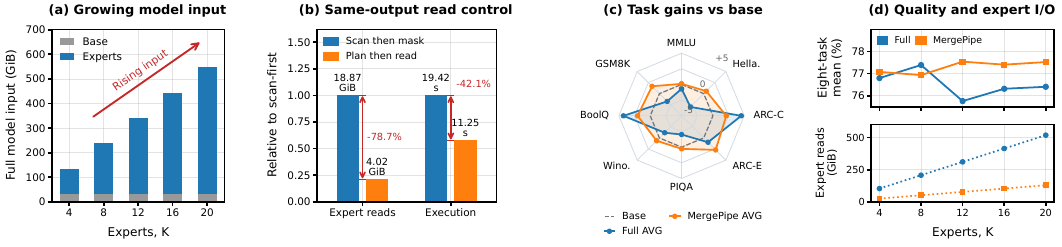}
  \caption{\textbf{Motivation for budgeted expert access.}
  (a) Full-read input grows with the expert pool, while the base input remains constant (Qwen3-8B; logical FP32 GiB).
  (b) Selecting before reading reduces input and execution time for the same merged checkpoint (Qwen3-0.6B, $K=20$, AVG). Bars normalize expert source reads and median execution time to scan-first, with absolute values labeled.
  (c) Selective access retains task gains over the base, on a common $[-5,5]$ percentage-point radial scale (Qwen3-8B, $K=20$, AVG).
  (d) The eight-benchmark mean (top) and logical FP32 expert reads (bottom) across pool sizes for Qwen3-8B AVG.}
  \label{fig:motivation}
\end{figure*}

\section{Introduction}
\label{sec:intro}
Large language model (LLM) development has increasingly shifted from training a single monolithic, dense model to composing models from multiple expert checkpoints or branches~\citep{naveed2025comprehensive}.
Existing LLMs are often maintained as families of checkpoints, consisting of a general-purpose base model and numerous domain-specialized experts (e.g., for mathematics~\citep{shao2024deepseekmath,yang2024qwen2}, code~\citep{hui2024qwen2,guo2024deepseek}, law~\citep{yue2024lawllm,cui2023chatlaw}, or biomedicine~\citep{xu2025lingshu}), trained at the scale of billions to trillions of tokens~\citep{yang2025qwen3,agarwal2025gpt}.
Rather than restarting training from scratch, contemporary development pipelines increasingly rely on \textbf{model merging} to combine such expert checkpoints, enabling multi-skill integration, domain adaptation~\citep{wang2025model,sung2023empirical}, and rapid iteration with modest additional compute~\citep{bidermanlora,lu2024twin}.
Unlike ensembling, which retains multiple models and aggregates predictions online at the cost of increased latency and memory~\citep{ganaie2022ensemble}, model merging operates directly on parameters to produce a single deployable model.
As a result, merging is used in recent large-scale model pipelines, including those of DeepSeek~\citep{deepseek2026v41,liu2024deepseek}, Qwen~\citep{yang2025qwen3,zhang2025qwen3embedding,tongyi2025deepresearch}, and Kimi~\citep{kimi2025k15}, where checkpoints are combined to continue training, integrate specialized capabilities, or transfer reasoning behavior.

Despite its growing importance, existing LLM merging pipelines are largely implemented in a system-agnostic manner.
Most current implementations treat model parameters as unstructured flat files and execute merging as a stateless, one-shot process~\citep{yang2024model,lu2024merge}.
Each merge invocation independently loads expert parameters, applies the merging logic, and materializes the output, without reuse across merges, explicit lineage tracking, or any notion of cost-aware planning.
As a result, expert parameters are repeatedly scanned in full, even when merging the same base model with an increasing set of experts.
In modern LLM pipelines, where checkpoints can span tens to hundreds of billions of parameters, this design causes merge I/O cost to scale linearly with the number of experts, quickly rendering large-scale merging expensive and impractical.
Importantly, these inefficiencies stem not from the merging algorithms themselves, but from the absence of a system-level abstraction that treats parameters, merge plans, and execution state as first-class entities.
Figure~\ref{fig:motivation}(a) illustrates this input-growth problem and the opportunity for planned access as the expert pool grows.
This pressure is especially acute for foundation models in a real-world scale, like DeepSeek, Kimi, or GLM~\citep{deepseek2026v41,kimi2025k2,glm2025arc}, where a checkpoint can contain hundreds of billions of parameters. Each added expert increases full-scan input, and testing multiple expert pools repeatedly moves many of the same weights.
This calls for database-style primitives over parameters, including a persistent block catalog, declarative plans with explicit costs, and lineage-tracked snapshots.

To understand why such execution models scale poorly, we examine the underlying cost structure of LLM merging.
The end-to-end cost of a merge can be decomposed into three main data movements: (i) reading the base model parameters, (ii) materializing the merged output checkpoint, and (iii) reading expert parameters.
The first two components are intrinsic to the semantics of model merging, as any merge must access the base model and produce a new checkpoint.
In contrast, expert parameter access exhibits fundamentally different behavior.
Under naive execution, expert checkpoints are accessed independently for each merge invocation, causing expert I/O cost to grow linearly with the number of experts $K$.
This $O(K)$ scaling quickly dominates the overall merge cost and accounts for the majority of data movement in large-scale merging workloads.
This decomposition exposes a crucial asymmetry for system design: \emph{base reads and output writes are checkpoint-level necessities, whereas expert-read cost can be controlled via access planning when a partial-update merge is acceptable.}
Consequently, controlling expert parameter access, rather than optimizing merge computation, becomes the primary strategy for scalable LLM merging.
Figure~\ref{fig:motivation}(b) compares two paths that apply the same updates. Scan-then-mask reads all expert parameters and discards unselected values. Plan-then-read fetches only selected blocks, cutting expert input by $78.7\%$ and median execution time by $42.1\%$ while producing the same checkpoint.

However, simply recognizing expert parameter access as the dominant cost is not sufficient to achieve scalable merging in practice.
Expert access patterns vary substantially across merging algorithms and workloads.
Dense algorithms uniformly combine parameters, as in model soups~\citep{wortsman2022model} and Task Arithmetic~\citep{ilharcoediting}, while sparse methods such as TIES~\citep{yadav2023ties} and DARE~\citep{yu2024language} prune or filter updates during aggregation. As a result, the potential benefit of reducing expert I/O differs widely across merging strategies, and cannot be captured by fixed heuristics or ad-hoc caching mechanisms.
Therefore, effective optimization requires a principled way to model and enforce expert access under different merging plans, together with direct evaluation of the induced quality tradeoff.

Moreover, introducing reuse, consistency, and lineage tracking into the merging process inevitably incurs system-level overheads.
While such overheads may outweigh optimization benefits in small-scale merging scenarios, they can be amortized as the number or size of expert checkpoints grows.
LLM merging calls for a system that can explicitly expose and control these trade-offs, allowing users to balance expert access and execution overhead according to workload characteristics.

To address these challenges, we propose \textbf{MergePipe}, a data management system designed for scalable and reproducible LLM merging.
Rather than introducing a new merging algorithm, MergePipe redefines model merging as a data management problem and provides a catalog-driven abstraction over model parameters, merge plans, and execution state.
In MergePipe, merge plans are treated as \emph{first-class objects} that explicitly capture which parameters are accessed, how they are combined, and under what resource constraints.
This design decouples parameter storage, merge planning, and execution, enabling reuse across merges and explicit control over expert access.
Specifically, MergePipe introduces a cost-aware planning framework that models expert parameter I/O as an explicit, budgeted resource.
Given a user-specified I/O budget, the planner schedules expert-block groups through deterministic candidate selection and exact byte admission.
The engine enforces these plans and records fine-grained execution lineage, ensuring reproducibility and incremental
reuse across merge iterations.

Experiments on Qwen and Llama checkpoints demonstrate MergePipe's central insight that expert parameter reads are the primary controllable cost in scalable LLM merging. Under a 25\% expert-read budget, MergePipe reduces expert reads by up to $78.7\%$ and achieves an observed $6.86\times$ end-to-end speedup when repeated merge requests reuse operator preparation. For Qwen3-8B weight averaging, Figures~\ref{fig:motivation}(c)--(d) show task-level changes at $K=20$ and track quality and expert input as the pool grows. Across eight downstream benchmarks, dense and sparse merges retain competitive quality, demonstrating that budget-aware access can reduce merge cost without exhaustive expert scans.

In summary, this work reveals three key insights:
\begin{itemize}
    \item \textbf{I1: Expert access is a controllable scalability bottleneck.} Full expert scans cause expert I/O to grow nearly linearly with $K$, whereas scalable merging hinges on reducing expert reads via budget-aware access.
    \item \textbf{I2: Budget-aware planning can preserve useful merge quality.} Reading approximately one quarter of expert parameters retains competitive eight-task performance, with improvements in several AVG and TIES configurations.
    \item \textbf{I3: Planning need not introduce another expert scan.} Identifier-based candidate generation uses metadata, while replayable plans and manifests expose the selected access set and its realized cost.
\end{itemize}
We make four contributions:
\begin{itemize}
    \item MergePipe, \textbf{the first data management system for iterative LLM merging} with explicit expert-read budgets, providing a catalog-driven data model over parameter blocks, merge plans, and execution lineage.
    \item We develop a budget-aware planning framework that binds the cost model to executable plans. It selects complete expert-block groups under a byte budget, avoiding repeated full-expert scans.
    \item We provide an execution engine with fine-grained lineage and a transaction-capable snapshot interface, enabling reproducible and auditable materialization under the planned budget.
    \item We evaluate scalability and merge quality on Qwen and Llama architectures with varying expert pools, byte budgets, and dense and sparse merge operators. With a 25\% budget, MergePipe reduces expert reads by up to $78.7\%$ and achieves an observed $6.86\times$ end-to-end speedup over naive full reads.
\end{itemize}

\section{Related Works}
\label{sec:related}
\subsection{LLM merging}
\label{sec:related-merging}
LLM merging aims to consolidate multiple trained models into a single model without retraining from scratch and has become a component of modern LLM development pipelines. Existing approaches can be broadly categorized into \emph{dense} and \emph{sparse} merging operators. Dense methods, such as weight averaging, model soups~\citep{wortsman2022model}, and Task Arithmetic~\citep{ilharcoediting}, combine aligned parameters globally. Sparse methods selectively incorporate task-specific updates to reduce interference, including TIES~\citep{yadav2023ties}, DARE~\citep{yu2024language}, and low-rank operators that exploit structure in task vectors~\citep{lu2024twin,liu2025lore}. More recent activation- and sensitivity-aware methods refine model contributions~\citep{nobari2025activation,liu2025sens}, while MoE-style approaches introduce routing to combine experts at inference time~\citep{sukhbaatar2024branch,liu20251bit}. Studies investigate empirical scaling laws and theoretical properties~\citep{wang2025model}, and surveys cover the broader literature~\citep{zhou2025democratizing}.

Despite their algorithmic diversity, existing merging methods predominantly focus on \emph{how} parameters should be combined, while assuming that expert parameters can be accessed at negligible cost.
In practical LLM pipelines, however, repeatedly reading expert checkpoints incurs substantial parameter I/O overhead that scales linearly with the number of experts.
This cost is both dominant and controllable, yet is largely abstracted away in prior work.
MergePipe addresses this orthogonal bottleneck by providing a budget-aware execution engine that enforces bounded expert reads.

\subsection{Machine Learning Management Systems}
\label{sec:related-management}
From a systems perspective, large-scale LLM development increasingly resembles a data-management workload over large immutable artifacts such as checkpoints, deltas, and derived variants, where indexing, reuse, and provenance become first-class requirements. Prior systems have studied model- and experiment-management abstractions such as ModelDB for lifecycle tracking and queryable metadata~\citep{vartak2016modeldb}, as well as end-to-end ML platforms such as MLflow that record runs, parameters, and artifacts~\citep{zaharia2018accelerating}. Data and version-control tools such as DVC~\citep{barreto2024dvc} and related work~\citep{van2017versioning,vadde2024devops} emphasize artifact versioning, repeatable pipelines, and auditable differences. Workflow engines and pipeline systems provide orchestration and caching~\citep{eggers2024automating,bux2015saasfee}, while database research on lineage and provenance establishes foundations for tracking derivations and inspecting data workflows~\citep{buneman2001and,green2007provenance,ruan2021lineagechain}. In contrast, MergePipe complements these management and provenance systems with reusable block-access plans and an explicit expert-read budget enforced during execution.

\section{System Overview}
\label{sec:method}
\label{app:formal}
\begin{figure*}[t]
    \centering
    \includegraphics[width=\textwidth]{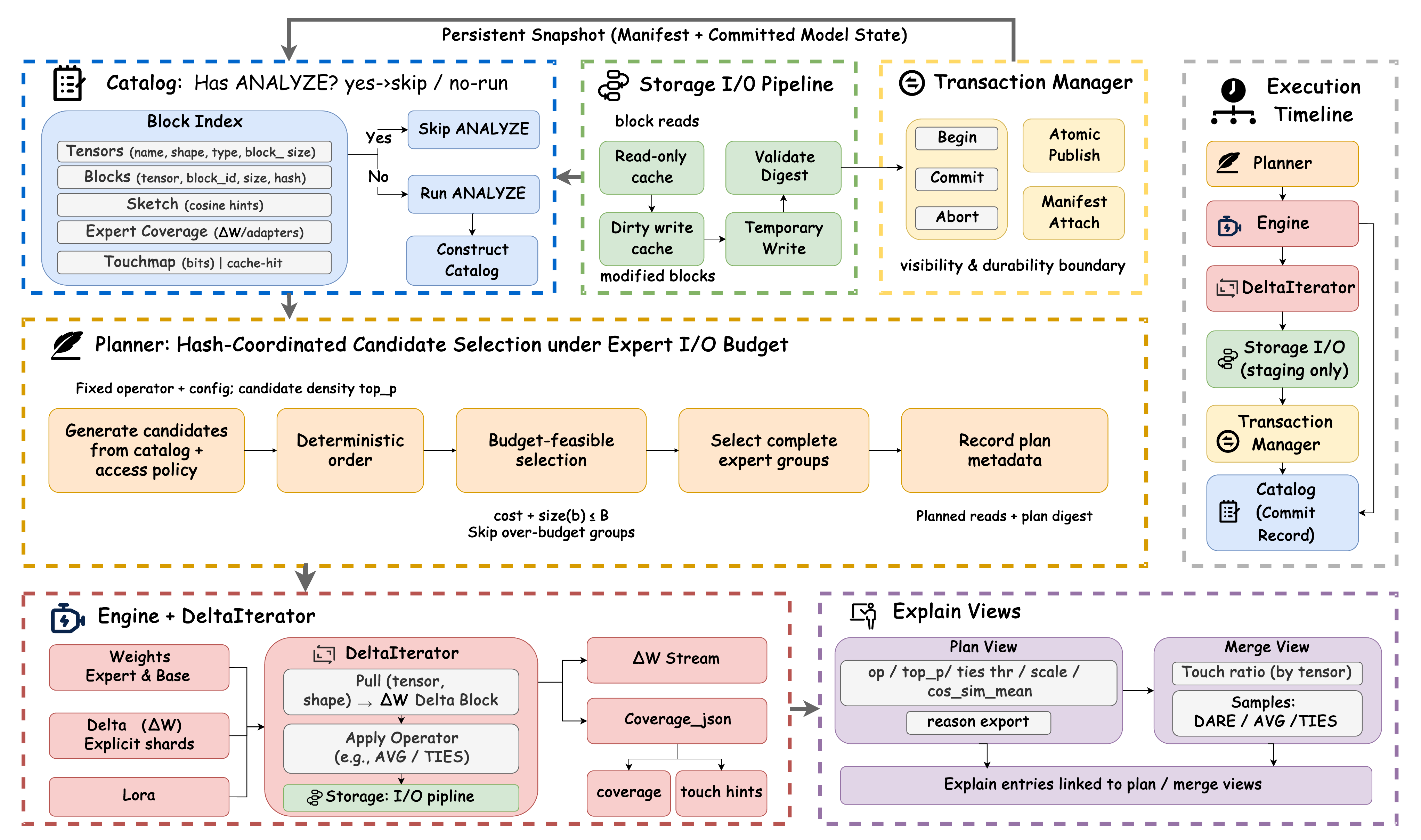}
    \caption{\textbf{MergePipe planning, execution, and publication.} The catalog supplies reusable metadata. The planner visits hash-selected candidates in deterministic order and admits complete expert groups under the I/O budget. The engine streams updates and records coverage for inspection. The storage and transaction interfaces stage writes, validate digests, and publish the snapshot with its manifest.}
    \label{fig:system-overview-appendix}
\end{figure*}

To address the scalability and reproducibility challenges in large-scale LLM merging, we present \textbf{MergePipe}, a data management system that treats merging as a data management workload. Instead of optimizing specific merge algorithms, MergePipe targets the underlying execution model by decoupling parameter storage, merge planning, and execution. Figure~\ref{fig:system-overview-appendix} overviews the system: (i) a persistent catalog and storage I/O pipeline, (ii) a budget-aware planner, (iii) a streaming execution engine, and (iv) transactional and explainability components for lineage. Together, they enable budgeted expert access, reuse across iterations, and auditable merges.

\subsection{Design Goals and Scope}
MergePipe targets \emph{iterative} merging where a shared base model is repeatedly merged with a growing set of experts under constrained I/O. Guided by the cost structure, we adopt:

\noindent\textbf{G1: Bounded expert I/O.}
Expert reads dominate merge cost and grow as $O(K)$ in naive pipelines; MergePipe treats expert access as a budgeted resource.

\noindent\textbf{G2: Explicit planning before execution.}
MergePipe separates planning from execution. Plans specify accessed parameters and resource constraints, enabling cost estimation, reuse, and budget-aware execution.

\noindent\textbf{G3: Persistent execution.}
MergePipe persists decisions, access, and lineage for audit, reuse, and recomputation.

\noindent\textbf{Scope:}
MergePipe manages and executes merging without introducing new merge algorithms. It is operator-agnostic, including weight averaging and TIES, and its storage interfaces support full weights, parameter deltas, and adapter-based experts. We focus on offline, disk-resident merging rather than training-time in-memory fusion. MergePipe merges parameter-aligned models and saves a complete checkpoint.

\subsection{Data Model and Catalog}
\label{sec:catalog-storage}
MergePipe is built around a persistent catalog that manages model parameters and merge-related metadata as first-class data. The catalog provides (i) block-granular views for costing and reuse, and (ii) snapshot and manifest identities for reproducible execution.

\noindent\textbf{Block:}
A model checkpoint $M$ consists of named tensors. Each tensor $T$ is partitioned by a deterministic function $\textsc{Partition}(T;s)$ into contiguous blocks $\{b\}$, where $s$ is the target block size and the final block may be shorter. A \emph{block id} is a stable identifier $\langle\mathit{model\_id},\mathit{tensor\_id},\mathit{block\_idx}\rangle$ that uniquely locates a block in storage.

\noindent\textbf{Snapshot and Manifest:}
A committed merge produces a \emph{snapshot} identified by $sid$ and a \emph{manifest} $\mathsf{man}(sid)$. The manifest binds the output to its inputs, operator, plan digest, touched blocks, and realized reads. In the block-storage interface it maps tensor-block keys to storage references; the measured checkpoint backend records the corresponding identities and selected ranges alongside a complete checkpoint. Snapshots are the unit of reuse and inspection.

\noindent\textbf{Immutability and Atomic Visibility.}
Committed snapshots are immutable: once $\mathsf{man}(sid)$ is published, its block mapping and metadata do not change. That interface publishes a new snapshot with a complete manifest or publishes nothing. The measured checkpoint backend records immutable input and output identities without invoking the transaction manager.

\noindent\textbf{Core catalog records.}
To support block-level cost estimation, reuse detection, and auditable lineage, MergePipe organizes a small set of structured records. Table~\ref{tab:catalog-schema} summarizes this logical record view: underlined fields together form the primary key (PK), uniquely identifying one record. A logical schema specifies fields and their relationships rather than a required file format; records can map to a key--value store, an embedded database, or checkpoint sidecars.

\begin{table}[t]
    \centering\footnotesize
    \caption{Catalog records for planning and reuse. Underlined fields form the primary key.}
    \label{tab:catalog-schema}
    \setlength{\tabcolsep}{3pt}
    \renewcommand{\arraystretch}{1.08}
    \begin{tabularx}{\columnwidth}{@{}lX@{}}
        \toprule
        \textbf{Record}    & \textbf{Key fields and attributes}                                                                                         \\
        \midrule
        \textsc{BlockMeta} & \underline{model\_id}, \underline{tensor\_id}, \underline{block\_idx}; bytes, shape, dtype, hash, sketch, layout           \\
        \textsc{TouchMap}  & \underline{sid}, \underline{tensor\_id}; touched\_blocks (bitmap or ranges)                                                \\
        \textsc{Coverage}  & \underline{sid}, \underline{tensor\_id}, \underline{block\_idx}; expert\_set\_digest (or list)                             \\
        \textsc{Plan}      & \underline{plan\_id}; base\_id, expert\_ids, op, budget\_B, selected\_blocks\_digest, $\widehat C_{\mathrm{expert}}$       \\
        \textsc{Manifest}  & \underline{sid}; plan\_id, base\_id, expert\_ids, op, budget\_B, realized $C_{\mathrm{expert}}$, output\_root, created\_at \\
        \bottomrule
    \end{tabularx}
\end{table}

\noindent\textbf{How the catalog enables planning and reuse.}
\textsc{BlockMeta} provides the minimal statistics needed for block-level cost accounting. \textsc{Plan} records the selected expert blocks under a budget and can be reused across iterative merges. \textsc{TouchMap} and \textsc{Coverage} summarize what was actually materialized and which experts contributed, enabling explainability and incremental recomputation. \textsc{Manifest} binds a plan to an immutable snapshot for reproducibility and auditing.

\subsection{Merge Planning and Execution Workflow}
MergePipe organizes model merging into analysis, planning, and execution. Analysis prepares reusable metadata and operator statistics; planning constructs a budget-aware access plan from the catalog; execution produces a complete merged model together with its manifest.

\noindent\textbf{Analysis.}
MergePipe checks for existing analysis results; on misses, it computes and persists the required layout metadata and operator statistics for reuse.

\noindent\textbf{Planning.}
Given a merge request and expert I/O budget, the planner estimates access costs from catalog metadata, generates deterministic hash candidates, and admits complete expert-block groups that fit the budget.

\noindent\textbf{Execution and commit.}
The engine enforces the plan through the delta-block access interface, incrementally applying merge operators to selected expert groups and materializing a complete output. The transaction-managed storage interface stages writes and publishes an immutable snapshot; the evaluated checkpoint path reads intervals directly and saves the resulting tensors and manifest. Touch maps and coverage summaries support explainability and reuse. Separating analysis, planning, and execution enables explicit resource control and reproducible merging without constraining the merge operator.

\section{Cost Model for Model Merging}
\label{sec:cost}
This section introduces a cost model for large-scale LLM merging.
The goal of the model is not to predict exact execution time, but to capture
the dominant cost factors that determine scalability under constrained I/O
resources.
The model provides a principled abstraction that underlies MergePipe's planner
and execution design.

\subsection{Overview and Assumptions}
We consider the problem of merging a base model with a set of expert models.
Let $\mathcal M=\{M_0,M_1,\ldots,M_K\}$ denote the models involved in a merge, where $M_0$ is the base model and $M_1,\ldots,M_K$ are expert models.
Each model consists of a collection of tensors, $M_i=\{T_{i,1},T_{i,2},\ldots,T_{i,n_i}\}$, where $n_i$ is the number of canonical tensors.
Each tensor is stored persistently on disk; we denote its accounted byte volume by $\operatorname{size}(T)$.
Parameter volumes use logical FP32 bytes; source I/O is measured separately in its stored dtype.
Let $\mathcal E_i\subseteq M_i$ contain the merge-eligible tensors: KEEP tensors are excluded from expert access, and tied aliases are counted once.

We focus on disk I/O cost as a primary bottleneck in large-scale merging.
Such workloads involve reading and writing tens to hundreds of gigabytes of parameters.
A key distinction in MergePipe is between costs that are intrinsic to the semantics of model merging and costs that can be controlled through planning decisions.
Only the latter are subject to optimization.

\subsection{Cost Decomposition}
\label{sec:access-cost}
We decompose the modeled I/O cost of a merge operation as:
\begin{equation}
C_{\mathrm{merge}}=C_{\mathrm{base}}+C_{\mathrm{expert}}+C_{\mathrm{out}}+C_{\mathrm{meta}}.
\label{eq:merge-cost}
\end{equation}
The individual components are defined as follows.

\noindent\textbf{Base Model Read Cost.}
The base model must be fully read to construct the merged model:
\begin{equation}
C_{\mathrm{base}}=\sum_{T\in M_0}\operatorname{size}(T).
\end{equation}
This cost is invariant across merge strategies and independent of the number of experts.

\noindent\textbf{Output Materialization Cost.}
The merged model $M_{\mathrm{merged}}$ must be fully materialized and written to storage:
\begin{equation}
C_{\mathrm{out}}=\sum_{T\in M_{\mathrm{merged}}}\operatorname{size}(T).
\end{equation}
The output preserves the base model's tensor structure.

\noindent\textbf{Metadata Cost.}
Metadata operations include lineage recording, hashing, and transactional commit:
\begin{equation}
C_{\mathrm{meta}}=C_{\mathrm{lineage}}+C_{\mathrm{hash}}+C_{\mathrm{commit}}.
\end{equation}
These bounded I/O terms vary little across merge strategies.
Commit costs apply to transaction-managed backends.

\noindent\textbf{Expert Read Cost.}
The dominant and controllable component is the expert read cost:
\begin{equation}
C_{\mathrm{expert}}=\sum_{i=1}^{K}\sum_{T\in\mathcal S_i}\operatorname{size}(T),
\end{equation}
where $\mathcal S_i\subseteq\mathcal E_i$ denotes the subset of tensors accessed from expert $M_i$.
Naive merging reads all eligible expert tensors:
\begin{equation}
C_{\mathrm{expert}}^{\mathrm{naive}}=C_{\mathrm{expert}}^{\mathrm{full}}(K)
=\sum_{i=1}^{K}\sum_{T\in\mathcal E_i}\operatorname{size}(T),
\end{equation}
which scales linearly with the number of experts $K$.
In contrast, MergePipe aims to reduce $C_{\mathrm{expert}}$ by selectively accessing the expert parameters.

\subsection{Block-Level Cost Estimation}
MergePipe refines expert cost estimation by operating at block granularity.
Each tensor $T$ is partitioned into a set of fixed-size blocks $T=\{b_1,\ldots,b_m\}$; the final block may be shorter.
The expert read cost can be expressed as:
\begin{equation}
C_{\mathrm{expert}}=\sum_{i=1}^{K}\sum_{u\in\mathcal B_i}\operatorname{size}(u),
\end{equation}
where $\mathcal B_i$ denotes the selected blocks from expert $M_i$.

The grouped policy selects the same block positions across experts.
A position $b=(t,j)$ identifies the group $G_b$ of corresponding blocks at tensor $t$ and block index $j$; its $K$ expert blocks are admitted together.
For plan notation, $\operatorname{size}(b)$ denotes the sum of these expert-block costs, including exact tail lengths.
For a plan $\pi$ selecting positions $\mathcal B$, the planned cost is
\begin{equation}
\widehat C_{\mathrm{expert}}(\pi)=\sum_{b\in\mathcal B}\operatorname{size}(b).
\label{eq:mask-cost}
\end{equation}
The corresponding expert update is $\Delta_i[b]=M_i[b]-M_0[b]$.

Tensor-level estimation is a special case of this formulation in which all blocks of a tensor are selected.
Block-level estimation enables finer-grained control over expert access and serves as the basis for MergePipe's planning mechanisms.

\subsection{Budget-Constrained Planning Objective}
MergePipe introduces an explicit I/O budget constraint $C_{\mathrm{expert}}\le B$ on execution-stage expert reads, where $B\ge0$ is a user-specified budget in logical FP32 bytes.

The budget applies exclusively to expert reads.
Base model reads, output materialization, and metadata operations are accounted for separately from this budget.
Operator-statistics construction is preparation; any such work performed within a run is included in its complete time.
Under this constraint, the planner selects expert-block groups according to the configured access policy while satisfying the expert-read budget.

The cost model provides a structured abstraction that guides budget-aware planning, described in Section~\ref{sec:planning}.
By separating fixed and controllable costs, the model enables predictable scaling behavior as the number of experts increases: while naive pipelines exhibit $O(K)$ expert I/O growth, MergePipe bounds expert I/O independently of $K$ under a fixed absolute budget $B$.
A pool-relative budget $B(K)=\rho C_{\mathrm{expert}}^{\mathrm{full}}(K)$ caps reads at a fraction $\rho$ of eligible expert input.

\section{Merge Planning}
\label{sec:planning}
This section describes the design of MergePipe's planner, which generates budget-aware merge plans based on the cost model in Section~\ref{sec:cost}.
The planner's objective is to control expert parameter access while preserving the semantics of the specified merge operator at selected positions.
Rather than optimizing merge computation, the planner explicitly reasons about expert I/O cost and enforces user-specified budgets.

\subsection{Planner Interface and Scope}
The planner takes as input:
(i) a merge request specifying a base model $M_0$, a set of expert models $\{M_i\}_{i=1}^{K}$, and a merge operator $\mathrm{op}$ like AVG or TIES with configuration $\theta$;
(ii) a user-specified expert I/O budget $B$;
and (iii) catalog metadata $\mathcal C$ produced by registration and analysis (Section~\ref{sec:catalog-storage}).

The planner outputs a \emph{merge plan} that declaratively specifies:
(a) which expert parameters (or blocks) are accessed,
(b) which merge operator and parameters are applied, and
(c) the expected expert read cost.
Plans are first-class objects for inspection, reuse, and independent execution.

\noindent\textbf{Planner scope.}
The planner does \emph{not} modify merge formulas or introduce new merge algorithms.
Instead, it determines \emph{which parameters are accessed} under constrained resources.
This separation ensures that MergePipe remains agnostic to merge operators while providing predictable system-level behavior.
We formalize a merge plan as an explicit selection-and-execution contract.

\begin{mpdefinition}[Merge Plan]
A merge plan is a tuple
\[
\pi=(\mathrm{op},\theta,\mathcal B,\mathrm{order},\mathsf{meta}),
\]
where $\mathrm{op}$ is the merge operator, $\theta$ denotes operator parameters and compatible statistics, and $\mathcal B$ contains selected positions of complete expert groups $G_b$.
Unselected positions retain the base.
The field $\mathrm{order}$ is a deterministic tensor or block traversal order; $\mathsf{meta}$ binds inputs, access-policy settings, budget, planned cost, and the plan digest.
\end{mpdefinition}

\begin{mpdefinition}[Feasibility]
\label{def:feasibility}
Let $\widehat C_{\mathrm{expert}}(\pi)$ be the planned expert read cost under block-level estimation in Section~\ref{sec:cost}.
A plan $\pi$ is \emph{budget-feasible} under expert I/O budget $B$ iff
\begin{equation}
\widehat C_{\mathrm{expert}}(\pi)\le B.
\label{eq:budget-feasible}
\end{equation}
\end{mpdefinition}

\subsection{Cost Binding to the Model}
The planner instantiates the cost model in Section~\ref{sec:cost} by binding each candidate plan $\pi$ to a planned expert read cost $\widehat C_{\mathrm{expert}}(\pi)$.
Only $\widehat C_{\mathrm{expert}}(\pi)$ participates in feasibility checks, while $C_{\mathrm{base}}$, $C_{\mathrm{out}}$, and $C_{\mathrm{meta}}$ are accounted for separately from the expert-read budget.
A plan is accepted only if it satisfies the budget-feasibility condition in Definition~\ref{def:feasibility}.

\subsection{Hash-Coordinated Block Selection}
\label{sec:access-planning}
To select expert parameters under budget constraints, the planner hashes stable tensor/block identifiers from the catalog.
This uses layout metadata, avoiding an expert-value scan for importance scoring.
Candidate density is budget-adapted and controlled by \texttt{top\_p} (reference $0.35$), independently of TIES' trimming ratio.
Each position represents all $K$ experts; explicit all-access plans bypass filtering.

The planner uses this policy solely for \emph{selection}; it does not alter merge operator semantics.
Under AVG, selected parameters are averaged across all experts; under TIES, the configured trimming and sign-consistent averaging rules apply with compatible statistics~\citep{yadav2023ties}.

\subsection{Budget-Aware Plan Generation}
MergePipe generates plans using a greedy procedure that incrementally selects expert-block groups under the explicit budget $B$.
Algorithm~\ref{alg:plangen-main} formalizes this process: the planner (i) generates hash-coordinated candidates from catalog metadata, (ii) iterates candidates in deterministic tensor/block order, and (iii) adds a group to the plan iff the incremental cost preserves feasibility, i.e., $\mathit{cost}+\operatorname{size}(b)\le B$.
Candidates that exceed the remaining budget are skipped.
Selection decisions and policy settings are recorded for reproducibility.
The plan $\pi$ is budget-feasible by construction and may leave budget unused.

\begin{algorithm}[t]
\caption{\textsc{PlanGen}: greedy budget-aware plan.}
\label{alg:plangen-main}
\KwData{Base $M_0$, experts $\{M_i\}_{i=1}^{K}$, catalog $\mathcal C$, operator $\mathrm{op}$, configuration $\theta$, budget $B$, access-policy settings}
\KwResult{Budget-feasible merge plan $\pi$}
\Begin{
  Bind inputs, layout, and group costs from $\mathcal C$\;
  $\mathrm{order}\leftarrow$ stable catalog tensor/block traversal\;
  Generate candidates from layout, $B$, and access policy\;
  $\mathcal B\leftarrow\emptyset$; $\mathit{cost}\leftarrow0$\;
  \For{candidate position $b$ in $\mathrm{order}$}{
    \eIf{$\mathit{cost}+\operatorname{size}(b)\le B$}{
      $\mathcal B\leftarrow\mathcal B\cup\{b\}$\;
      $\mathit{cost}\leftarrow\mathit{cost}+\operatorname{size}(b)$\;
    }{
      Skip group $G_b$\;
    }
  }
  $\mathsf{meta}\leftarrow(\text{input bindings},B,\text{policy settings},\mathit{cost})$\;
  Attach digest of inputs and all plan fields\;
  \Return{$\pi=(\mathrm{op},\theta,\mathcal B,\mathrm{order},\mathsf{meta})$}\;
}
\end{algorithm}

In practice, planning overhead is negligible compared to execution I/O time and is amortized across iterative merge workflows via compatible plan reuse.

\section{Execution Engine}
\label{sec:engine}
\label{sec:budget-execution}
MergePipe's execution engine enforces a planner-produced merge plan $\pi$ and materializes a merged \emph{snapshot} under an explicit expert I/O budget.
Algorithm~\ref{alg:execute-main} defines the execution semantics of the transaction-capable storage interface.
The checkpoint backend uses direct interval reads and buffers output tensors before saving the complete checkpoint and manifest; it does not invoke transaction-manager publication.

\subsection{Execution Semantics and Budget Soundness}
Let $C_{\mathrm{expert}}^{\mathrm{run}}(\pi)$ denote the realized logical FP32 expert reads during execution.
In Step (1), the engine fetches only selected expert groups, each at most once, so the realized expert I/O is bounded by the plan and the user budget:
\begin{equation}
C_{\mathrm{expert}}^{\mathrm{run}}(\pi)
\le\sum_{b\in\mathcal B}\operatorname{size}(b)
=\widehat C_{\mathrm{expert}}(\pi)\le B.
\end{equation}
This property follows directly because $\pi$ explicitly enumerates all expert groups the engine is allowed to access, and the engine performs no additional expert parameter reads during execution.
Execution charges the group costs from Section~\ref{sec:cost}.

The output is a \emph{complete checkpoint}: base tensors initialize the output, selected positions are updated, and all tensors are saved.
Only selected expert blocks are read. Unselected and KEEP positions retain the base.

\subsection{DeltaIterator and Operator Application}
\label{sec:operator-semantics}
The storage interface exposes a unified \texttt{DeltaIterator} for weights, deltas, and adapters.
For tensor $t$, \textsc{InitDeltaIterator} constructs $D$ such that $D.\textsc{Pull}(b)$ returns exactly the selected expert contributions $\{\Delta_i[b]\}$ for block $b$ (Algorithm~\ref{alg:execute-main}, Step (1)), reusing the loaded base tensor.
\textsc{ApplyOperator} consumes expert weights directly for AVG and deltas with compatible global statistics for TIES, without modifying operator semantics at selected positions; $\pi$ only controls \emph{which} expert information is accessed.

\begin{algorithm}[t]
\caption{\textsc{ExecuteMerge}: Budget-enforced streaming execution with atomic commit.}
\label{alg:execute-main}
\KwData{Plan $\pi$, base $M_0$, experts $\{M_i\}_{i=1}^{K}$, storage $\mathcal S$, catalog $\mathcal C$, transaction manager $\mathcal T$}
\KwResult{Snapshot identity $sid$ and manifest $\mathsf{man}$}
\Begin{
  \textbf{Transaction and staging:}\;
  Validate input/state bindings and plan feasibility\;
  $\mathcal T.\textsc{Begin}()$\;
  $w\leftarrow\mathcal S.\textsc{OpenStagingWriter}()$\;
  $\mathit{touch}\leftarrow\emptyset$; $\mathit{coverage}\leftarrow\emptyset$; $\mathit{cost}\leftarrow0$\;
  \textbf{(1) Stream selected groups under plan $\pi$:}\;
  \For{base tensor $t$ in $\pi.\mathrm{order}$}{
    Load base $x_0$; initialize output $x\leftarrow x_0$\;
    $D\leftarrow\textsc{InitDeltaIterator}(t,\pi,x_0,\{M_i\})$\;
    \For{selected position $b$ of $t$ in $\pi.\mathcal B$}{
      $V\leftarrow\{M_i[b]\}_{i=1}^{K}$ (AVG) or $D.\textsc{Pull}(b)$ (TIES)\;
      $x[b]\leftarrow\textsc{ApplyOperator}(x_0[b],V,\pi.\mathrm{op},\pi.\theta)$\;
      $\mathit{cost}\leftarrow\mathit{cost}+\operatorname{size}(b)$\;
      Record $b$ in $\mathit{touch}$ and its experts in $\mathit{coverage}$\;
    }
    Buffer output tensor $(t,x)$ in $w$\;
  }
  Assert $\mathit{cost}=\widehat C_{\mathrm{expert}}(\pi)\le\pi.\mathsf{meta}.B$\;
  \textbf{(2) Validate and atomically publish snapshot:}\;
  Write buffered tensors to staging as a complete checkpoint\;
  Record tensor hashes and validate input/output identities\;
  $\mathsf{man}\leftarrow\mathcal C.\textsc{BuildManifest}(\pi,\mathit{touch},\mathit{coverage},\mathit{cost})$\;
  Stage $\mathsf{man}$; validate its file and catalog digests\;
  $sid\leftarrow\mathcal T.\textsc{AtomicPublish}(w,\mathsf{man})$\;
  $\mathcal C.\textsc{CommitRecord}(sid,\mathsf{man})$; $\mathcal T.\textsc{Commit}()$\;
  \Return{$(sid,\mathsf{man})$}\;
}
\end{algorithm}

\subsection{Atomic Publish and Manifested Lineage}
All writes in the transaction-managed storage interface are staged before publication (Algorithm~\ref{alg:execute-main}, Step (2)).
The engine then builds a manifest $\mathsf{man}\leftarrow\mathcal C.\textsc{BuildManifest}(\pi,\mathit{touch},\mathit{coverage},\mathit{cost})$ and atomically publishes the new snapshot id $sid$ via $\mathcal T.\textsc{AtomicPublish}(w,\mathsf{man})$.
Before publication, the staged manifest's presence and digest are checked against its catalog record.
Under this publication contract, a merge either commits a single new snapshot $(sid,\mathsf{man})$ or leaves no externally visible partial state.

\section{Experiments}
\label{sec:experiments}
The goal of this section is to empirically validate the key insights identified in Sections~\ref{sec:intro} and~\ref{sec:cost}, and to demonstrate that MergePipe delivers predictable and scalable performance by explicitly controlling expert parameter access. Specifically, our experiments are organized around the following insights:
\begin{table}[t]
\centering\footnotesize
\caption{End-to-end merge time at $K=20$. Full is Naive. MP uses a 25\% expert-read budget.}
\label{tab:cpu-matched}
\setlength{\tabcolsep}{0pt}
\begin{tabular*}{\columnwidth}{@{\extracolsep{\fill}}lcrrrr@{}}\toprule
Model & Op. & Full (s) & MP (s) & Speedup & Access (\%) \\
\midrule
Qwen3-0.6B & AVG & 99.14 & 50.98 & 1.94$\times$ & 21.33 \\
Qwen3-0.6B & TIES & 356.89 & 52.04 & 6.86$\times$ & 21.33 \\
\midrule
Qwen3-1.7B & AVG & 103.43 & 61.61 & 1.68$\times$ & 25.00 \\
Qwen3-1.7B & TIES & 880.92 & 236.97 & 3.72$\times$ & 25.00 \\
\midrule
Qwen3-8B & AVG & 1023.12 & 685.93 & 1.49$\times$ & 25.00 \\
Qwen3-8B & TIES & 5713.60 & 1134.32 & 5.04$\times$ & 25.00 \\
\midrule
Llama-3.2-3B & AVG & 566.24 & 232.17 & 2.44$\times$ & 25.00 \\
Llama-3.2-3B & TIES & 2157.59 & 513.57 & 4.20$\times$ & 25.00 \\
\midrule
Llama-3.1-8B & AVG & 1012.93 & 664.32 & 1.52$\times$ & 25.00 \\
Llama-3.1-8B & TIES & 5874.54 & 1692.13 & 3.47$\times$ & 25.00 \\
\bottomrule\end{tabular*}
\end{table}

\begin{itemize}
    \item \textbf{I1. Expert access is the controllable source of input growth.} Full scans tie data movement to pool size. Budgeting curbs this growth, leaving checkpoint materialization as a fixed cost.
    \item \textbf{I2. High merge quality does not require exhaustive expert access.} AVG and TIES retain competitive quality across families while saving I/O and time.
    \item \textbf{I3. Resource control introduces little management overhead.} Planning and metadata management add little work relative to complete merging; persistent artifacts and compatible state support reuse across requests.
    \item \textbf{I4. Scoring cost matters when choosing an access policy.} Value-based ranking adds a scan without consistently improving quality. Candidate density governs how much of the budget metadata-only selection uses.
\end{itemize}

\begin{figure*}[t]
    \centering
    \includegraphics[width=\textwidth]{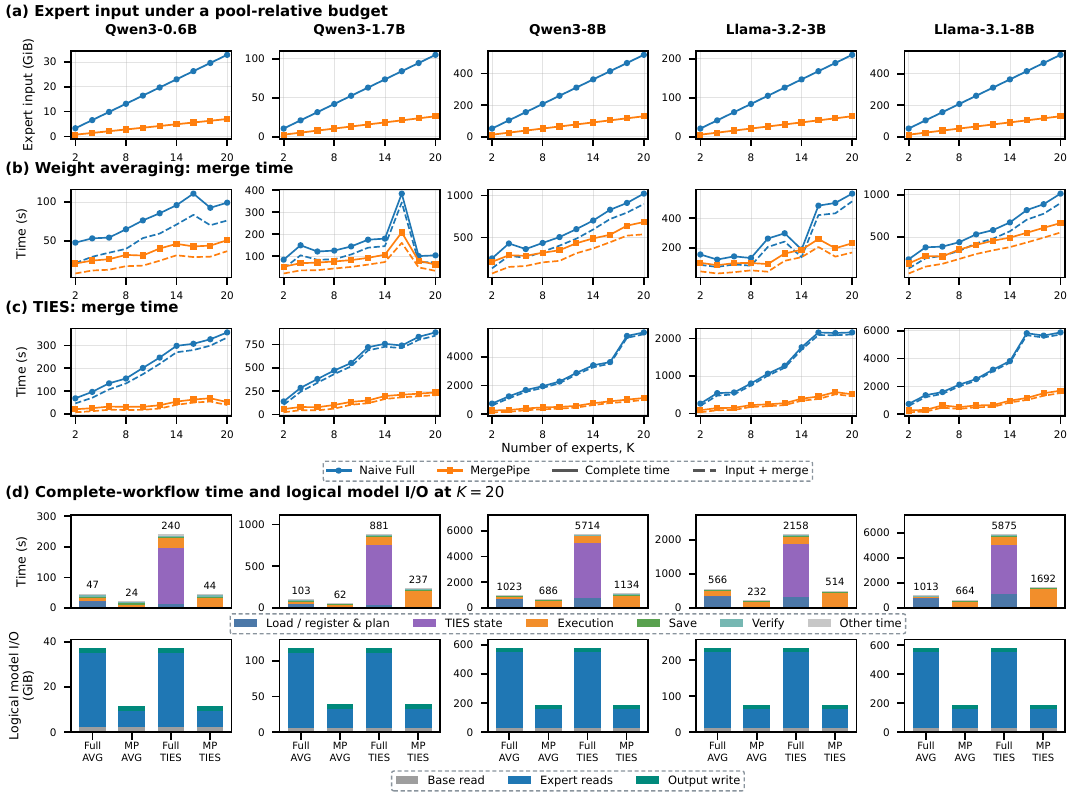}
    \caption{\textbf{Expert reads, merge latency, and cost breakdown by model and expert-pool size.} (a) Logical expert input for Naive full reads and MergePipe with a 25\% budget. (b)--(c) Solid lines show complete time and dashed lines show input and merge phases through execution for AVG and TIES. (d) At $K=20$, the upper stacks break down complete time, and the lower stacks show logical FP32 base reads, expert reads, and output writes. Naive constructs TIES thresholds and signs, and MergePipe binds prepared statistics. Other time is the remainder after the displayed stages.}
    \label{fig:cpu-scaling}
\end{figure*}

\subsection{Experimental Setup}
\label{sec:experimental-setup}
\textbf{Models and experts.}
We evaluate MergePipe on five representative open-source LLMs from the
Llama and Qwen families:
\{\textit{Llama-3.1-8B}, \textit{Llama-3.2-3B}, \textit{Qwen3-0.6B},
\textit{Qwen3-1.7B}, and \textit{Qwen3-8B}\}.
These models span parameter scales from 0.6B to 8B.
All experiments use the official HuggingFace checkpoints. Expert pools follow fixed-order nested prefixes with even $K=2$--$20$. Quality evaluation covers \textit{Qwen3-0.6B}, \textit{Qwen3-8B}, and \textit{Llama-3.2-3B} at $K\in\{4,8,12,16,20\}$. Embeddings, normalization parameters, and the output head retain their base values.

\textbf{Merging operators.}
We select AVG and TIES to test generality across dense and sparse merging. AVG averages expert weights; TIES uses global trimming (keep ratio $0.6$), sign-consistent means, and scale $1$. MergePipe uses grouped hash selection, \texttt{top\_p}=0.35, and $B(K)=0.25C_{\mathrm{expert}}^{\mathrm{full}}(K)$ for scaling; quality experiments also use $50\%/5\%$ caps.

\textbf{Baselines.}
We compare MergePipe against naive merging pipelines that implement the same merging operators but treat model parameters as unstructured files. Naive independently scans all required expert parameters, with no reuse, planning, or budget enforcement, reflecting the execution model of existing open-source merging scripts.

\textbf{Metrics and Benchmarks.}
We report (i) \textbf{logical FP32 expert-read volume} (GiB), (ii) \textbf{end-to-end wall-clock time}, and (iii) \textbf{relative improvement} over naive execution. These metrics directly correspond to the cost components defined in Section~\ref{sec:cost}, with a focus on the dominant expert read cost $C_{\text{expert}}$. To assess whether reduced expert access preserves model quality, we evaluate downstream performance on MMLU~\citep{hendrycks2021mmlu}, HellaSwag~\citep{zellers2019hellaswag}, ARC-Challenge/Easy~\citep{clark2018arc}, PIQA~\citep{bisk2020piqa}, WinoGrande~\citep{sakaguchi2020winogrande}, BoolQ~\citep{clark2019boolq}, and GSM8K~\citep{cobbe2021gsm8k}. We pool MMLU 5-shot accuracy over all 14,042 questions in 57 subjects. HellaSwag and ARC-C/E use 0-shot length-normalized accuracy. PIQA, WinoGrande, and BoolQ use 0-shot accuracy. GSM8K uses 8-shot CoT with greedy decoding, a 512-new-token limit, and strict exact match. All scores are percentages, with Mean equally weighting the eight tasks.

\textbf{System configuration.}
Main merging uses two Intel Xeon Platinum 8358 processors (64 cores, 128 hardware threads), six compute threads, and shared GPFS without global cache clearing. Benchmark evaluation uses one NVIDIA A800-SXM4-80GB GPU. The scaling and quality--cost studies report per-configuration median wall times.

\textbf{Reproducibility.}
MergePipe persists merge plans, execution manifests, and lineage metadata, enabling deterministic re-execution and post-hoc inspection.

\begin{table*}[t]
\centering\scriptsize
\setlength{\tabcolsep}{1pt}
\renewcommand{\arraystretch}{1.05}
\caption{Merge quality and cost across Qwen and Llama. Budgets, access, and scores are percentages. Time covers the complete merge, and I/O counts logical FP32 expert reads. Changes are relative to Full for the same model, pool size, and operator.}
\label{tab:quality-eight}
\renewcommand{\tabularxcolumn}[1]{m{#1}}
\begin{tabularx}{\textwidth}{@{}>{\centering\arraybackslash}m{48pt}>{\centering\arraybackslash}m{14pt}>{\centering\arraybackslash}m{19pt}>{\centering\arraybackslash}m{24pt}>{\centering\arraybackslash}m{24pt}*{9}{>{\centering\arraybackslash}X}>{\centering\arraybackslash}m{30pt}>{\centering\arraybackslash}m{32pt}>{\centering\arraybackslash}m{27pt}>{\centering\arraybackslash}m{32pt}@{}}
\toprule
Model & $K$ & Op. & Budget & Access & MMLU & Hella. & ARC-C & ARC-E & PIQA & Wino. & BoolQ & GSM8K & Mean & \shortstack{Time\\(s)} & $\Delta$Time & \shortstack{I/O\\(GiB)} & $\Delta$I/O \\
\midrule
 & -- & \cellcolor{qualityBase}Base & \cellcolor{qualityBase}-- & \cellcolor{qualityBase}-- & \cellcolor{qualityBase}47.33 & \cellcolor{qualityBase}47.32 & \cellcolor{qualityBase}33.96 & \cellcolor{qualityBase}55.93 & \cellcolor{qualityBase}67.52 & \cellcolor{qualityBase}55.80 & \cellcolor{qualityBase}63.94 & \cellcolor{qualityBase}41.47 & \cellcolor{qualityBase}51.66 & \cellcolor{qualityBase}-- & \cellcolor{qualityBase}-- & \cellcolor{qualityBase}-- & \cellcolor{qualityBase}-- \\
\cmidrule(lr){2-18}
 &  & \cellcolor{qualityShade} & \cellcolor{qualityShade}Full & \cellcolor{qualityShade}100.00 & \cellcolor{qualityShade}46.39 & \cellcolor{qualityShade}48.74 & \cellcolor{qualityShade}35.67 & \cellcolor{qualityShade}62.88 & \cellcolor{qualityShade}68.66 & \cellcolor{qualityShade}57.70 & \cellcolor{qualityShade}67.61 & \cellcolor{qualityShade}42.99 & \cellcolor{qualityShade}53.83 & \cellcolor{qualityShade}53.4 & \cellcolor{qualityShade}-- & \cellcolor{qualityShade}6.56 & \cellcolor{qualityShade}-- \\
 &  & \cellcolor{qualityShade} & \cellcolor{qualityShade}50 & \cellcolor{qualityShade}33.38 & \cellcolor{qualityShade}47.10 & \cellcolor{qualityShade}48.22 & \cellcolor{qualityShade}35.24 & \cellcolor{qualityShade}61.11 & \cellcolor{qualityShade}67.90 & \cellcolor{qualityShade}56.67 & \cellcolor{qualityShade}58.62 & \cellcolor{qualityShade}42.84 & \cellcolor{qualityShade}52.21 & \cellcolor{qualityShade}28.8 & \cellcolor{qualityShade}\textcolor{qualityGain}{\mbox{\(\downarrow\,46.1\%\)}} & \cellcolor{qualityShade}2.19 & \cellcolor{qualityShade}\textcolor{qualityGain}{\mbox{\(\downarrow\,66.6\%\)}} \\
 &  & \cellcolor{qualityShade} & \cellcolor{qualityShade}25 & \cellcolor{qualityShade}21.33 & \cellcolor{qualityShade}47.14 & \cellcolor{qualityShade}48.28 & \cellcolor{qualityShade}34.81 & \cellcolor{qualityShade}60.19 & \cellcolor{qualityShade}68.17 & \cellcolor{qualityShade}57.22 & \cellcolor{qualityShade}58.44 & \cellcolor{qualityShade}43.59 & \cellcolor{qualityShade}52.23 & \cellcolor{qualityShade}24.1 & \cellcolor{qualityShade}\textcolor{qualityGain}{\mbox{\(\downarrow\,54.8\%\)}} & \cellcolor{qualityShade}1.40 & \cellcolor{qualityShade}\textcolor{qualityGain}{\mbox{\(\downarrow\,78.7\%\)}} \\
 &  & \cellcolor{qualityShade}\multirow[c]{-4}{*}{AVG} & \cellcolor{qualityShade}5 & \cellcolor{qualityShade}4.93 & \cellcolor{qualityShade}47.44 & \cellcolor{qualityShade}47.42 & \cellcolor{qualityShade}34.22 & \cellcolor{qualityShade}56.65 & \cellcolor{qualityShade}67.19 & \cellcolor{qualityShade}56.43 & \cellcolor{qualityShade}62.05 & \cellcolor{qualityShade}41.93 & \cellcolor{qualityShade}51.67 & \cellcolor{qualityShade}18.0 & \cellcolor{qualityShade}\textcolor{qualityGain}{\mbox{\(\downarrow\,66.2\%\)}} & \cellcolor{qualityShade}0.32 & \cellcolor{qualityShade}\textcolor{qualityGain}{\mbox{\(\downarrow\,95.1\%\)}} \\
\cmidrule(lr){3-18}
 &  &  & Full & 100.00 & 39.37 & 44.99 & 32.51 & 59.89 & 65.61 & 56.04 & 70.83 & 12.89 & 47.77 & 96.9 & -- & 6.56 & -- \\
 &  &  & 50 & 33.38 & 45.90 & 47.35 & 35.67 & 61.15 & 67.03 & 56.27 & 67.92 & 38.59 & 52.49 & 26.2 & \textcolor{qualityGain}{\mbox{\(\downarrow\,72.9\%\)}} & 2.19 & \textcolor{qualityGain}{\mbox{\(\downarrow\,66.6\%\)}} \\
 &  &  & 25 & 21.33 & 46.82 & 47.69 & 34.81 & 60.06 & 67.14 & 55.01 & 62.97 & 40.33 & 51.85 & 17.8 & \textcolor{qualityGain}{\mbox{\(\downarrow\,81.6\%\)}} & 1.40 & \textcolor{qualityGain}{\mbox{\(\downarrow\,78.7\%\)}} \\
 & \multirow[c]{-8}{*}{4} & \multirow[c]{-4}{*}{TIES} & 5 & 4.93 & 46.99 & 47.39 & 33.70 & 57.07 & 67.41 & 56.27 & 60.70 & 41.09 & 51.33 & 13.6 & \textcolor{qualityGain}{\mbox{\(\downarrow\,86.0\%\)}} & 0.32 & \textcolor{qualityGain}{\mbox{\(\downarrow\,95.1\%\)}} \\
\cmidrule(lr){2-18}
 &  & \cellcolor{qualityShade} & \cellcolor{qualityShade}Full & \cellcolor{qualityShade}100.00 & \cellcolor{qualityShade}47.51 & \cellcolor{qualityShade}49.35 & \cellcolor{qualityShade}36.86 & \cellcolor{qualityShade}62.33 & \cellcolor{qualityShade}68.17 & \cellcolor{qualityShade}56.59 & \cellcolor{qualityShade}71.53 & \cellcolor{qualityShade}44.35 & \cellcolor{qualityShade}54.59 & \cellcolor{qualityShade}126.0 & \cellcolor{qualityShade}-- & \cellcolor{qualityShade}32.81 & \cellcolor{qualityShade}-- \\
 &  & \cellcolor{qualityShade} & \cellcolor{qualityShade}50 & \cellcolor{qualityShade}33.38 & \cellcolor{qualityShade}47.60 & \cellcolor{qualityShade}48.50 & \cellcolor{qualityShade}35.41 & \cellcolor{qualityShade}59.26 & \cellcolor{qualityShade}67.63 & \cellcolor{qualityShade}55.64 & \cellcolor{qualityShade}62.08 & \cellcolor{qualityShade}43.44 & \cellcolor{qualityShade}52.44 & \cellcolor{qualityShade}27.8 & \cellcolor{qualityShade}\textcolor{qualityGain}{\mbox{\(\downarrow\,77.9\%\)}} & \cellcolor{qualityShade}10.95 & \cellcolor{qualityShade}\textcolor{qualityGain}{\mbox{\(\downarrow\,66.6\%\)}} \\
 &  & \cellcolor{qualityShade} & \cellcolor{qualityShade}25 & \cellcolor{qualityShade}21.33 & \cellcolor{qualityShade}47.59 & \cellcolor{qualityShade}48.14 & \cellcolor{qualityShade}35.15 & \cellcolor{qualityShade}58.63 & \cellcolor{qualityShade}67.52 & \cellcolor{qualityShade}56.59 & \cellcolor{qualityShade}61.99 & \cellcolor{qualityShade}44.05 & \cellcolor{qualityShade}52.46 & \cellcolor{qualityShade}23.9 & \cellcolor{qualityShade}\textcolor{qualityGain}{\mbox{\(\downarrow\,81.0\%\)}} & \cellcolor{qualityShade}7.00 & \cellcolor{qualityShade}\textcolor{qualityGain}{\mbox{\(\downarrow\,78.7\%\)}} \\
 &  & \cellcolor{qualityShade}\multirow[c]{-4}{*}{AVG} & \cellcolor{qualityShade}5 & \cellcolor{qualityShade}4.93 & \cellcolor{qualityShade}47.45 & \cellcolor{qualityShade}47.49 & \cellcolor{qualityShade}34.39 & \cellcolor{qualityShade}56.44 & \cellcolor{qualityShade}67.52 & \cellcolor{qualityShade}56.27 & \cellcolor{qualityShade}63.21 & \cellcolor{qualityShade}40.94 & \cellcolor{qualityShade}51.71 & \cellcolor{qualityShade}18.3 & \cellcolor{qualityShade}\textcolor{qualityGain}{\mbox{\(\downarrow\,85.5\%\)}} & \cellcolor{qualityShade}1.62 & \cellcolor{qualityShade}\textcolor{qualityGain}{\mbox{\(\downarrow\,95.1\%\)}} \\
\cmidrule(lr){3-18}
 &  &  & Full & 100.00 & 45.46 & 46.68 & 34.39 & 61.41 & 67.63 & 56.75 & 63.55 & 38.82 & 51.83 & 356.9 & -- & 32.81 & -- \\
 &  &  & 50 & 33.38 & 46.78 & 47.65 & 34.47 & 60.27 & 67.95 & 55.80 & 63.91 & 40.79 & 52.20 & 72.9 & \textcolor{qualityGain}{\mbox{\(\downarrow\,79.6\%\)}} & 10.95 & \textcolor{qualityGain}{\mbox{\(\downarrow\,66.6\%\)}} \\
 &  &  & 25 & 21.33 & 46.76 & 47.49 & 34.39 & 58.42 & 67.90 & 55.09 & 59.42 & 43.06 & 51.57 & 52.0 & \textcolor{qualityGain}{\mbox{\(\downarrow\,85.4\%\)}} & 7.00 & \textcolor{qualityGain}{\mbox{\(\downarrow\,78.7\%\)}} \\
\multirow[c]{-17}{*}{Qwen3-0.6B} & \multirow[c]{-8}{*}{20} & \multirow[c]{-4}{*}{TIES} & 5 & 4.93 & 47.27 & 47.42 & 34.04 & 57.37 & 67.14 & 56.04 & 62.91 & 42.08 & 51.78 & 27.6 & \textcolor{qualityGain}{\mbox{\(\downarrow\,92.3\%\)}} & 1.62 & \textcolor{qualityGain}{\mbox{\(\downarrow\,95.1\%\)}} \\
\midrule
 & -- & \cellcolor{qualityBase}Base & \cellcolor{qualityBase}-- & \cellcolor{qualityBase}-- & \cellcolor{qualityBase}76.94 & \cellcolor{qualityBase}78.67 & \cellcolor{qualityBase}57.17 & \cellcolor{qualityBase}79.80 & \cellcolor{qualityBase}79.27 & \cellcolor{qualityBase}72.06 & \cellcolor{qualityBase}83.00 & \cellcolor{qualityBase}83.17 & \cellcolor{qualityBase}76.26 & \cellcolor{qualityBase}-- & \cellcolor{qualityBase}-- & \cellcolor{qualityBase}-- & \cellcolor{qualityBase}-- \\
\cmidrule(lr){2-18}
 &  & \cellcolor{qualityShade} & \cellcolor{qualityShade}Full & \cellcolor{qualityShade}100.00 & \cellcolor{qualityShade}75.26 & \cellcolor{qualityShade}75.02 & \cellcolor{qualityShade}59.13 & \cellcolor{qualityShade}80.68 & \cellcolor{qualityShade}77.20 & \cellcolor{qualityShade}71.59 & \cellcolor{qualityShade}87.06 & \cellcolor{qualityShade}88.40 & \cellcolor{qualityShade}76.79 & \cellcolor{qualityShade}430.5 & \cellcolor{qualityShade}-- & \cellcolor{qualityShade}103.50 & \cellcolor{qualityShade}-- \\
 &  & \cellcolor{qualityShade} & \cellcolor{qualityShade}50 & \cellcolor{qualityShade}34.80 & \cellcolor{qualityShade}76.74 & \cellcolor{qualityShade}78.02 & \cellcolor{qualityShade}58.45 & \cellcolor{qualityShade}82.49 & \cellcolor{qualityShade}79.38 & \cellcolor{qualityShade}72.30 & \cellcolor{qualityShade}85.08 & \cellcolor{qualityShade}84.08 & \cellcolor{qualityShade}77.07 & \cellcolor{qualityShade}341.1 & \cellcolor{qualityShade}\textcolor{qualityGain}{\mbox{\(\downarrow\,20.8\%\)}} & \cellcolor{qualityShade}36.02 & \cellcolor{qualityShade}\textcolor{qualityGain}{\mbox{\(\downarrow\,65.2\%\)}} \\
 &  & \cellcolor{qualityShade} & \cellcolor{qualityShade}25 & \cellcolor{qualityShade}25.00 & \cellcolor{qualityShade}76.95 & \cellcolor{qualityShade}78.81 & \cellcolor{qualityShade}58.28 & \cellcolor{qualityShade}81.65 & \cellcolor{qualityShade}79.43 & \cellcolor{qualityShade}72.38 & \cellcolor{qualityShade}84.89 & \cellcolor{qualityShade}84.23 & \cellcolor{qualityShade}77.08 & \cellcolor{qualityShade}272.7 & \cellcolor{qualityShade}\textcolor{qualityGain}{\mbox{\(\downarrow\,36.7\%\)}} & \cellcolor{qualityShade}25.87 & \cellcolor{qualityShade}\textcolor{qualityGain}{\mbox{\(\downarrow\,75.0\%\)}} \\
 &  & \cellcolor{qualityShade}\multirow[c]{-4}{*}{AVG} & \cellcolor{qualityShade}5 & \cellcolor{qualityShade}5.00 & \cellcolor{qualityShade}76.93 & \cellcolor{qualityShade}78.71 & \cellcolor{qualityShade}57.51 & \cellcolor{qualityShade}80.81 & \cellcolor{qualityShade}79.05 & \cellcolor{qualityShade}72.06 & \cellcolor{qualityShade}83.79 & \cellcolor{qualityShade}79.61 & \cellcolor{qualityShade}76.06 & \cellcolor{qualityShade}231.5 & \cellcolor{qualityShade}\textcolor{qualityGain}{\mbox{\(\downarrow\,46.2\%\)}} & \cellcolor{qualityShade}5.17 & \cellcolor{qualityShade}\textcolor{qualityGain}{\mbox{\(\downarrow\,95.0\%\)}} \\
\cmidrule(lr){3-18}
 &  &  & Full & 100.00 & 75.57 & 75.32 & 59.73 & 80.98 & 77.80 & 72.93 & 86.82 & 88.55 & 77.21 & 1252.4 & -- & 103.50 & -- \\
 &  &  & 50 & 34.80 & 76.78 & 78.30 & 57.76 & 82.49 & 79.22 & 72.45 & 85.20 & 84.00 & 77.03 & 435.2 & \textcolor{qualityGain}{\mbox{\(\downarrow\,65.2\%\)}} & 36.02 & \textcolor{qualityGain}{\mbox{\(\downarrow\,65.2\%\)}} \\
 &  &  & 25 & 25.00 & 76.95 & 78.95 & 57.94 & 81.57 & 79.43 & 72.53 & 84.65 & 85.14 & 77.15 & 300.3 & \textcolor{qualityGain}{\mbox{\(\downarrow\,76.0\%\)}} & 25.87 & \textcolor{qualityGain}{\mbox{\(\downarrow\,75.0\%\)}} \\
 & \multirow[c]{-8}{*}{4} & \multirow[c]{-4}{*}{TIES} & 5 & 5.00 & 76.83 & 78.68 & 57.17 & 80.89 & 79.16 & 72.22 & 83.91 & 80.44 & 76.16 & 234.2 & \textcolor{qualityGain}{\mbox{\(\downarrow\,81.3\%\)}} & 5.17 & \textcolor{qualityGain}{\mbox{\(\downarrow\,95.0\%\)}} \\
\cmidrule(lr){2-18}
 &  & \cellcolor{qualityShade} & \cellcolor{qualityShade}Full & \cellcolor{qualityShade}100.00 & \cellcolor{qualityShade}76.25 & \cellcolor{qualityShade}75.67 & \cellcolor{qualityShade}61.69 & \cellcolor{qualityShade}80.77 & \cellcolor{qualityShade}77.26 & \cellcolor{qualityShade}70.88 & \cellcolor{qualityShade}87.28 & \cellcolor{qualityShade}81.43 & \cellcolor{qualityShade}76.40 & \cellcolor{qualityShade}1023.1 & \cellcolor{qualityShade}-- & \cellcolor{qualityShade}517.50 & \cellcolor{qualityShade}-- \\
 &  & \cellcolor{qualityShade} & \cellcolor{qualityShade}50 & \cellcolor{qualityShade}34.80 & \cellcolor{qualityShade}77.09 & \cellcolor{qualityShade}78.24 & \cellcolor{qualityShade}58.87 & \cellcolor{qualityShade}82.83 & \cellcolor{qualityShade}78.94 & \cellcolor{qualityShade}73.01 & \cellcolor{qualityShade}84.83 & \cellcolor{qualityShade}83.09 & \cellcolor{qualityShade}77.11 & \cellcolor{qualityShade}918.0 & \cellcolor{qualityShade}\textcolor{qualityGain}{\mbox{\(\downarrow\,10.3\%\)}} & \cellcolor{qualityShade}180.08 & \cellcolor{qualityShade}\textcolor{qualityGain}{\mbox{\(\downarrow\,65.2\%\)}} \\
 &  & \cellcolor{qualityShade} & \cellcolor{qualityShade}25 & \cellcolor{qualityShade}25.00 & \cellcolor{qualityShade}77.05 & \cellcolor{qualityShade}79.24 & \cellcolor{qualityShade}59.30 & \cellcolor{qualityShade}82.49 & \cellcolor{qualityShade}79.54 & \cellcolor{qualityShade}72.69 & \cellcolor{qualityShade}85.02 & \cellcolor{qualityShade}84.84 & \cellcolor{qualityShade}77.52 & \cellcolor{qualityShade}685.9 & \cellcolor{qualityShade}\textcolor{qualityGain}{\mbox{\(\downarrow\,33.0\%\)}} & \cellcolor{qualityShade}129.37 & \cellcolor{qualityShade}\textcolor{qualityGain}{\mbox{\(\downarrow\,75.0\%\)}} \\
 &  & \cellcolor{qualityShade}\multirow[c]{-4}{*}{AVG} & \cellcolor{qualityShade}5 & \cellcolor{qualityShade}5.00 & \cellcolor{qualityShade}77.00 & \cellcolor{qualityShade}78.84 & \cellcolor{qualityShade}57.59 & \cellcolor{qualityShade}80.77 & \cellcolor{qualityShade}79.33 & \cellcolor{qualityShade}72.30 & \cellcolor{qualityShade}83.79 & \cellcolor{qualityShade}80.06 & \cellcolor{qualityShade}76.21 & \cellcolor{qualityShade}529.7 & \cellcolor{qualityShade}\textcolor{qualityGain}{\mbox{\(\downarrow\,48.2\%\)}} & \cellcolor{qualityShade}25.87 & \cellcolor{qualityShade}\textcolor{qualityGain}{\mbox{\(\downarrow\,95.0\%\)}} \\
\cmidrule(lr){3-18}
 &  &  & Full & 100.00 & 71.08 & 64.78 & 51.62 & 71.30 & 74.37 & 70.01 & 84.25 & 0.00 & 60.93 & 5713.6 & -- & 517.50 & -- \\
 &  &  & 50 & 34.80 & 75.02 & 73.28 & 56.57 & 78.07 & 78.29 & 72.93 & 78.23 & 18.57 & 66.37 & 1621.0 & \textcolor{qualityGain}{\mbox{\(\downarrow\,71.6\%\)}} & 180.08 & \textcolor{qualityGain}{\mbox{\(\downarrow\,65.2\%\)}} \\
 &  &  & 25 & 25.00 & 76.63 & 78.37 & 61.01 & 84.47 & 79.11 & 73.32 & 86.61 & 84.69 & 78.02 & 1134.3 & \textcolor{qualityGain}{\mbox{\(\downarrow\,80.1\%\)}} & 129.37 & \textcolor{qualityGain}{\mbox{\(\downarrow\,75.0\%\)}} \\
\multirow[c]{-17}{*}{Qwen3-8B} & \multirow[c]{-8}{*}{20} & \multirow[c]{-4}{*}{TIES} & 5 & 5.00 & 76.91 & 78.44 & 58.19 & 81.69 & 79.43 & 72.85 & 84.19 & 80.29 & 76.50 & 626.0 & \textcolor{qualityGain}{\mbox{\(\downarrow\,89.0\%\)}} & 25.87 & \textcolor{qualityGain}{\mbox{\(\downarrow\,95.0\%\)}} \\
\midrule
 & -- & \cellcolor{qualityBase}Base & \cellcolor{qualityBase}-- & \cellcolor{qualityBase}-- & \cellcolor{qualityBase}56.27 & \cellcolor{qualityBase}73.73 & \cellcolor{qualityBase}45.90 & \cellcolor{qualityBase}71.80 & \cellcolor{qualityBase}76.44 & \cellcolor{qualityBase}69.30 & \cellcolor{qualityBase}72.94 & \cellcolor{qualityBase}28.81 & \cellcolor{qualityBase}61.90 & \cellcolor{qualityBase}-- & \cellcolor{qualityBase}-- & \cellcolor{qualityBase}-- & \cellcolor{qualityBase}-- \\
\cmidrule(lr){2-18}
 &  & \cellcolor{qualityShade} & \cellcolor{qualityShade}Full & \cellcolor{qualityShade}100.00 & \cellcolor{qualityShade}55.62 & \cellcolor{qualityShade}75.42 & \cellcolor{qualityShade}48.38 & \cellcolor{qualityShade}74.49 & \cellcolor{qualityShade}77.91 & \cellcolor{qualityShade}69.06 & \cellcolor{qualityShade}76.42 & \cellcolor{qualityShade}27.90 & \cellcolor{qualityShade}63.15 & \cellcolor{qualityShade}168.9 & \cellcolor{qualityShade}-- & \cellcolor{qualityShade}42.00 & \cellcolor{qualityShade}-- \\
 &  & \cellcolor{qualityShade} & \cellcolor{qualityShade}50 & \cellcolor{qualityShade}34.36 & \cellcolor{qualityShade}56.40 & \cellcolor{qualityShade}74.13 & \cellcolor{qualityShade}46.84 & \cellcolor{qualityShade}72.85 & \cellcolor{qualityShade}77.04 & \cellcolor{qualityShade}69.22 & \cellcolor{qualityShade}74.62 & \cellcolor{qualityShade}30.10 & \cellcolor{qualityShade}62.65 & \cellcolor{qualityShade}116.8 & \cellcolor{qualityShade}\textcolor{qualityGain}{\mbox{\(\downarrow\,30.9\%\)}} & \cellcolor{qualityShade}14.43 & \cellcolor{qualityShade}\textcolor{qualityGain}{\mbox{\(\downarrow\,65.6\%\)}} \\
 &  & \cellcolor{qualityShade} & \cellcolor{qualityShade}25 & \cellcolor{qualityShade}25.00 & \cellcolor{qualityShade}56.11 & \cellcolor{qualityShade}74.01 & \cellcolor{qualityShade}46.76 & \cellcolor{qualityShade}71.80 & \cellcolor{qualityShade}76.93 & \cellcolor{qualityShade}69.69 & \cellcolor{qualityShade}74.22 & \cellcolor{qualityShade}29.57 & \cellcolor{qualityShade}62.39 & \cellcolor{qualityShade}90.2 & \cellcolor{qualityShade}\textcolor{qualityGain}{\mbox{\(\downarrow\,46.6\%\)}} & \cellcolor{qualityShade}10.50 & \cellcolor{qualityShade}\textcolor{qualityGain}{\mbox{\(\downarrow\,75.0\%\)}} \\
 &  & \cellcolor{qualityShade}\multirow[c]{-4}{*}{AVG} & \cellcolor{qualityShade}5 & \cellcolor{qualityShade}4.99 & \cellcolor{qualityShade}56.09 & \cellcolor{qualityShade}73.67 & \cellcolor{qualityShade}45.99 & \cellcolor{qualityShade}71.76 & \cellcolor{qualityShade}77.09 & \cellcolor{qualityShade}69.46 & \cellcolor{qualityShade}73.49 & \cellcolor{qualityShade}27.82 & \cellcolor{qualityShade}61.92 & \cellcolor{qualityShade}71.2 & \cellcolor{qualityShade}\textcolor{qualityGain}{\mbox{\(\downarrow\,57.9\%\)}} & \cellcolor{qualityShade}2.10 & \cellcolor{qualityShade}\textcolor{qualityGain}{\mbox{\(\downarrow\,95.0\%\)}} \\
\cmidrule(lr){3-18}
 &  &  & Full & 100.00 & 47.24 & 75.21 & 49.23 & 73.74 & 76.39 & 68.59 & 76.70 & 15.77 & 60.36 & 544.7 & -- & 42.00 & -- \\
 &  &  & 50 & 34.36 & 55.88 & 74.92 & 47.44 & 74.45 & 77.86 & 69.30 & 75.96 & 29.42 & 63.15 & 205.7 & \textcolor{qualityGain}{\mbox{\(\downarrow\,62.2\%\)}} & 14.43 & \textcolor{qualityGain}{\mbox{\(\downarrow\,65.6\%\)}} \\
 &  &  & 25 & 25.00 & 55.72 & 74.72 & 46.59 & 72.98 & 77.86 & 69.53 & 75.02 & 27.82 & 62.53 & 147.7 & \textcolor{qualityGain}{\mbox{\(\downarrow\,72.9\%\)}} & 10.50 & \textcolor{qualityGain}{\mbox{\(\downarrow\,75.0\%\)}} \\
 & \multirow[c]{-8}{*}{4} & \multirow[c]{-4}{*}{TIES} & 5 & 4.99 & 56.09 & 73.77 & 46.42 & 72.31 & 76.99 & 69.22 & 73.61 & 29.26 & 62.21 & 117.1 & \textcolor{qualityGain}{\mbox{\(\downarrow\,78.5\%\)}} & 2.10 & \textcolor{qualityGain}{\mbox{\(\downarrow\,95.0\%\)}} \\
\cmidrule(lr){2-18}
 &  & \cellcolor{qualityShade} & \cellcolor{qualityShade}Full & \cellcolor{qualityShade}100.00 & \cellcolor{qualityShade}59.75 & \cellcolor{qualityShade}71.83 & \cellcolor{qualityShade}49.66 & \cellcolor{qualityShade}71.51 & \cellcolor{qualityShade}75.95 & \cellcolor{qualityShade}69.77 & \cellcolor{qualityShade}73.73 & \cellcolor{qualityShade}10.99 & \cellcolor{qualityShade}60.40 & \cellcolor{qualityShade}566.2 & \cellcolor{qualityShade}-- & \cellcolor{qualityShade}210.00 & \cellcolor{qualityShade}-- \\
 &  & \cellcolor{qualityShade} & \cellcolor{qualityShade}50 & \cellcolor{qualityShade}34.36 & \cellcolor{qualityShade}57.71 & \cellcolor{qualityShade}74.07 & \cellcolor{qualityShade}47.35 & \cellcolor{qualityShade}74.28 & \cellcolor{qualityShade}77.09 & \cellcolor{qualityShade}69.61 & \cellcolor{qualityShade}76.12 & \cellcolor{qualityShade}27.52 & \cellcolor{qualityShade}62.97 & \cellcolor{qualityShade}458.0 & \cellcolor{qualityShade}\textcolor{qualityGain}{\mbox{\(\downarrow\,19.1\%\)}} & \cellcolor{qualityShade}72.15 & \cellcolor{qualityShade}\textcolor{qualityGain}{\mbox{\(\downarrow\,65.6\%\)}} \\
 &  & \cellcolor{qualityShade} & \cellcolor{qualityShade}25 & \cellcolor{qualityShade}25.00 & \cellcolor{qualityShade}56.76 & \cellcolor{qualityShade}73.76 & \cellcolor{qualityShade}46.93 & \cellcolor{qualityShade}72.64 & \cellcolor{qualityShade}77.04 & \cellcolor{qualityShade}69.38 & \cellcolor{qualityShade}75.29 & \cellcolor{qualityShade}25.02 & \cellcolor{qualityShade}62.10 & \cellcolor{qualityShade}232.2 & \cellcolor{qualityShade}\textcolor{qualityGain}{\mbox{\(\downarrow\,59.0\%\)}} & \cellcolor{qualityShade}52.50 & \cellcolor{qualityShade}\textcolor{qualityGain}{\mbox{\(\downarrow\,75.0\%\)}} \\
 &  & \cellcolor{qualityShade}\multirow[c]{-4}{*}{AVG} & \cellcolor{qualityShade}5 & \cellcolor{qualityShade}4.99 & \cellcolor{qualityShade}55.89 & \cellcolor{qualityShade}73.80 & \cellcolor{qualityShade}46.33 & \cellcolor{qualityShade}71.84 & \cellcolor{qualityShade}77.31 & \cellcolor{qualityShade}69.53 & \cellcolor{qualityShade}74.10 & \cellcolor{qualityShade}28.66 & \cellcolor{qualityShade}62.18 & \cellcolor{qualityShade}231.2 & \cellcolor{qualityShade}\textcolor{qualityGain}{\mbox{\(\downarrow\,59.2\%\)}} & \cellcolor{qualityShade}10.49 & \cellcolor{qualityShade}\textcolor{qualityGain}{\mbox{\(\downarrow\,95.0\%\)}} \\
\cmidrule(lr){3-18}
 &  &  & Full & 100.00 & 26.74 & 30.19 & 21.42 & 34.51 & 58.38 & 52.49 & 38.13 & 0.00 & 32.73 & 2157.6 & -- & 210.00 & -- \\
 &  &  & 50 & 34.36 & 27.52 & 53.76 & 28.16 & 44.65 & 69.91 & 61.17 & 64.53 & 0.08 & 43.72 & 753.9 & \textcolor{qualityGain}{\mbox{\(\downarrow\,65.1\%\)}} & 72.15 & \textcolor{qualityGain}{\mbox{\(\downarrow\,65.6\%\)}} \\
 &  &  & 25 & 25.00 & 35.65 & 59.38 & 32.94 & 52.99 & 72.58 & 62.90 & 67.25 & 1.14 & 48.10 & 513.6 & \textcolor{qualityGain}{\mbox{\(\downarrow\,76.2\%\)}} & 52.50 & \textcolor{qualityGain}{\mbox{\(\downarrow\,75.0\%\)}} \\
\multirow[c]{-17}{*}{Llama-3.2-3B} & \multirow[c]{-8}{*}{20} & \multirow[c]{-4}{*}{TIES} & 5 & 4.99 & 53.92 & 70.05 & 43.34 & 66.71 & 75.84 & 68.27 & 72.51 & 11.68 & 57.79 & 269.1 & \textcolor{qualityGain}{\mbox{\(\downarrow\,87.5\%\)}} & 10.49 & \textcolor{qualityGain}{\mbox{\(\downarrow\,95.0\%\)}} \\
\bottomrule
\end{tabularx}
\end{table*}

\subsection{I1: Scaling with Number of Experts}
\label{app:overhead}
We study how MergePipe scales as the expert set grows, using AVG and TIES as the merge Operators and varying the number of experts from 2 up to 20. Figure~\ref{fig:cpu-scaling} reports expert input, end-to-end wall time, and the composition of time and model I/O across five model families. Table~\ref{tab:cpu-matched} summarizes $K=20$.

\textbf{Expert I/O scales from full scans to budgeted access.}
Figure~\ref{fig:cpu-scaling}(a) shows that Naive's logical expert-read volume grows nearly linearly with $K$ across all five models, consistent with the $O(K)$ expert-read term in our cost model (Section~\ref{sec:cost}). In contrast, MergePipe reduces the volume read per additional expert to roughly one quarter of Naive's. At $K=20$, reads fall from $517.50$ to $129.37$~GiB for Qwen3-8B and from $520.00$ to $130.00$~GiB for Llama-3.1-8B, saving about $390$~GiB each.

\textbf{Wall time follows reduced expert access.}
Figure~\ref{fig:cpu-scaling}(b)--(c) reports wall-clock time for AVG and TIES. As $K$ grows, Naive generally takes longer as it scans more expert parameters. MergePipe reduces this cost through
budgeted reads and completes merges faster across all five models at $K=20$. On Qwen3-8B, the speedups are $1.49\times$ for AVG and $5.04\times$ for TIES. The largest speedup is $6.86\times$ for TIES
on Qwen3-0.6B. For TIES, MergePipe reuses prepared statistics, while Naive recomputes them for each merge. The wall-time curves show occasional spikes without corresponding jumps in logical expert-read volume, which may reflect contention for shared CPU and storage resources.

\textbf{Budgeting shifts the remaining execution cost.}
The paired stacks in Figure~\ref{fig:cpu-scaling}(d) show which data volumes shrink and where wall time is spent. With 20 Qwen3-8B experts, Naive AVG spends $728.96$ seconds loading and registering checkpoints, about $71\%$ of its complete time. Experts contribute $517.50$~GiB of the $578.53$~GiB of logical model I/O, including the base and output. MergePipe reduces expert input to $129.37$~GiB while the logical base and output volumes remain fixed. In Naive TIES, constructing thresholds and signs takes $4262.10$ seconds. MergePipe reuses compatible state and spends $999.65$ seconds in execution, which combines checkpoint reads with operator computation. Saving and verifying the output accounts for another $121.85$ seconds. The expert pool drives data movement, while state reuse and output materialization also shape the total time.

\subsection{I2: Budget-Aware Planning and Model Quality}
\label{sec:quality-eight}
\label{app:budget}
\begin{figure*}[t]
    \centering
    \includegraphics[width=\textwidth]{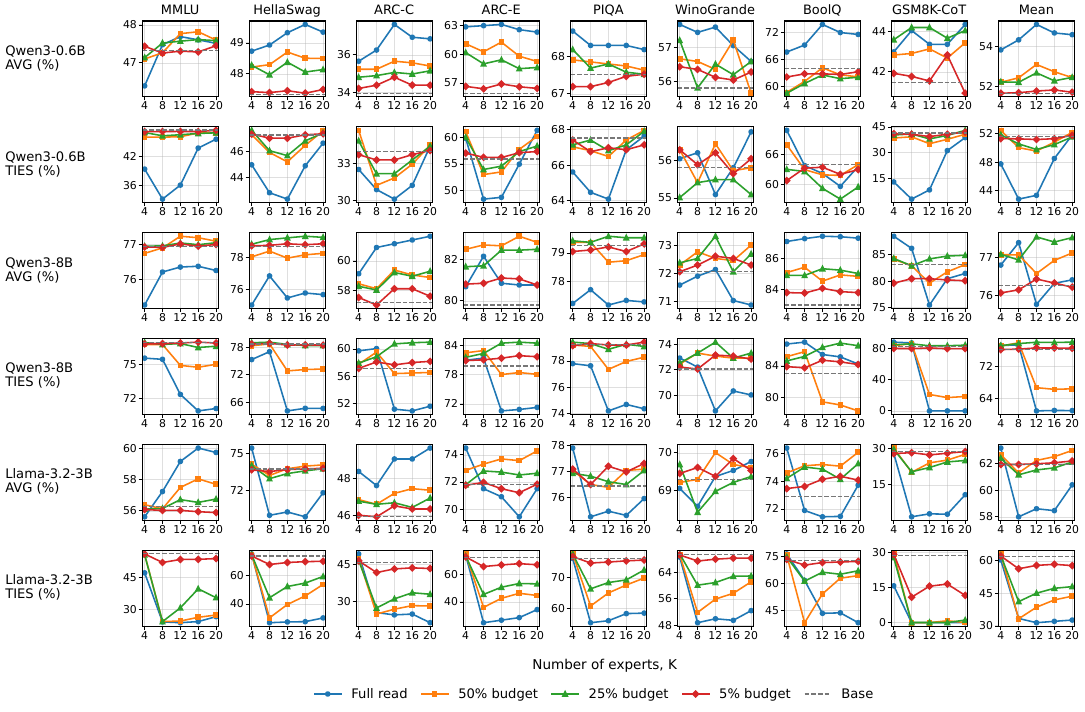}
    \caption{\textbf{Quality across expert-pool sizes.} The first eight columns show individual benchmarks; the rightmost shows their equal-weight mean. Rows show AVG and TIES for Qwen3-0.6B, Qwen3-8B, and Llama-3.2-3B. Colors identify Full and three budgets; the dashed line is the base.}
    \label{fig:budget-main}
\end{figure*}

We next study whether reduced access preserves merge quality across model scales and architectures. Table~\ref{tab:quality-eight} reports benchmark scores, merge time, and expert I/O for Qwen and Llama at $K=4$ and $K=20$, with savings relative to the corresponding full merge. Figure~\ref{fig:budget-main} covers all five pool sizes.

\textbf{Most expert reads can be avoided while retaining useful quality.}
At Qwen3-0.6B $K=20$, $21.33\%$ access retains an AVG mean of $52.46$, above the base's $51.66$ and $2.13$ points below Full, while complete time falls from $126.03$ to $23.89$ seconds and input from $32.81$ to $7.00$ GiB. TIES stays within $0.27$ points of Full. For this expert pool, the small changes in mean benchmark score suggest that reading the remaining expert blocks offers limited benefit relative to its I/O cost, particularly for TIES.

\textbf{Larger checkpoints retain the access--quality advantage.}
At Qwen3-8B $K=20$, 25\% access improves AVG from $76.40$ to $77.52$, cuts complete time from $1023.12$ to $685.93$ seconds, and improves TIES from $60.93$ to $78.02$. These results show that MergePipe can improve both merge efficiency and downstream quality at the 8B scale, using just a quarter of the expert input to outperform full-read merging on both AVG and TIES.

\textbf{The benefit extends to another model architecture.}
At Llama-3.2-3B $K=20$, 25\% access improves AVG from $60.40$ to $62.10$, cuts complete time from $566.24$ to $232.17$ seconds, and reduces input from $210.00$ to $52.50$ GiB. Even at 5\% access, AVG reaches $62.18$ and TIES improves from $32.73$ to $57.79$, extending the benefit beyond Qwen.

\subsection{I3: Execution Overheads and System Costs}
We measure the cost of planning and maintaining metadata. To quantify the savings from reading and merging fewer expert blocks, we compare full and budgeted access with a shared MergePipe executor and TIES state.

\textbf{Planning overhead is negligible.}
In Table~\ref{tab:observed-overheads}, checkpoint registration takes $0.461$ seconds and planning takes $0.084$ seconds, or $1.42\%$ and $0.26\%$ of merge execution, respectively. Binding the prepared TIES state takes $1.44$ milliseconds. These measurements show that checkpoint registration, cost modeling, and plan generation add little overhead relative to the $32.486$-second execution stage.
\begin{table}[t]
\centering\footnotesize
\caption{System overheads for Qwen3-0.6B TIES at $K=20$ with a 25\% budget.}
\label{tab:observed-overheads}
\setlength{\tabcolsep}{0pt}
\begin{tabular*}{\columnwidth}{@{\extracolsep{\fill}}lcc@{}}\toprule
Metric & Absolute value & Relative cost \\
\midrule
Checkpoint registration & 0.461 s & 1.42\% of execution \\
Planning & 0.084 s & 0.26\% \\
TIES state binding & 1.44 ms & 0.004\% \\
Merge execution & 32.486 s & 100.00\% \\
\midrule
Catalog & 5.24 MiB & 0.053\% of total I/O \\
Plan artifact & 1.35 MiB & 0.014\% \\
Manifest & 3.14 MiB & 0.032\% \\
\bottomrule\end{tabular*}
\end{table}

\textbf{Metadata costs are modest.}
We measure metadata overhead against the $9.73$~GiB of application-level I/O across the merge workflow. The catalog, plan artifact, and manifest account for $5.24$, $1.35$, and $3.14$~MiB, respectively, or less than $0.10\%$ combined. The counters include intercepted reads and writes for verification and temporary data, excluding memory-mapped transfers.

\begin{figure}[t]
    \centering
    \includegraphics[width=\columnwidth]{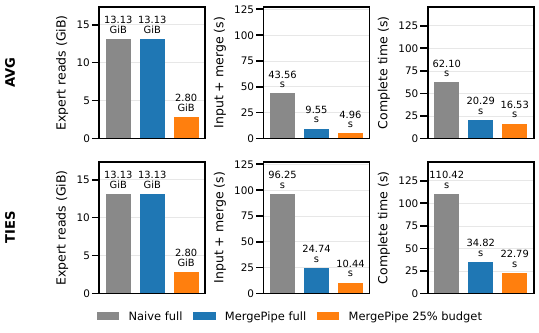}
    \caption{\textbf{Cost of full and budgeted access.} Input + merge includes checkpoint loading or registration, planning and state handling where applicable, and merge execution. Naive builds TIES state on each invocation. Both MergePipe paths reuse the same prepared state.}
    \label{fig:access-mechanism}
\end{figure}

\textbf{Access selection and state reuse provide distinct benefits.}
Figure~\ref{fig:access-mechanism} compares Naive, MergePipe full access, and MergePipe with a 25\% budget on eight Qwen3-0.6B experts. The full-access paths produce identical saved weights for each operator. Naive takes $62.10$ seconds for AVG and $110.42$ seconds for TIES, including fresh TIES state construction. Within MergePipe, the two access settings share the same executor and prepared TIES state. Budgeting cuts expert reads from $13.13$ to $2.80$~GiB and reduces input-to-merge time from $9.55$ to $4.96$ seconds for AVG and from $24.74$ to $10.44$ seconds for TIES. Reusing TIES statistics eliminates repeated construction of global trimming thresholds and signs. Budgeting further reduces the number of expert blocks the executor reads and merges.

\subsection{I4: Ablation and Sensitivity Analysis}
\label{sec:access-controls}
We vary candidate density to measure its effect on realized reads, merge time, and quality. We then match the read volume across selection policies to isolate how the chosen blocks affect quality and how much the policies cost to execute.
\begin{figure}[t]
    \centering
    \includegraphics[width=\columnwidth]{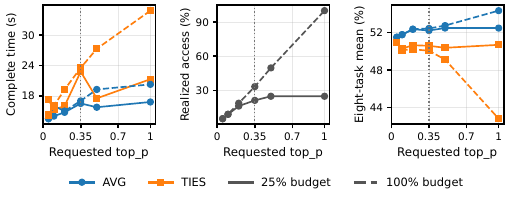}
    \caption{\textbf{Sensitivity to candidate density.} Qwen3-0.6B, $K=8$. The plots show complete time, realized access, and mean benchmark score under two budgets. Dotted lines mark the default candidate density.}
    \label{fig:access-sensitivity}
\end{figure}
\begin{figure}[t]
    \centering
    \includegraphics[width=\columnwidth]{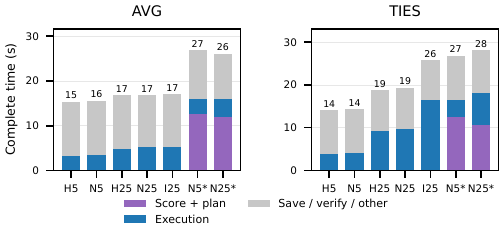}
    \caption{\textbf{Complete access-policy costs.} Qwen3-0.6B, $K=8$. H denotes grouped Hash, N grouped Norm/byte, and I independent Hash. Numeric suffixes give budget percentages, and * includes first-request scoring.}
    \label{fig:policy-costs}
\end{figure}
\textbf{The binding access constraint shifts as candidates become plentiful.}
At a 25\% allowance, sparse candidates leave budget unused. Realized access rises from $5.26\%$ at \texttt{top\_p}$=0.05$ to $24.93\%$ at $0.5$ and then plateaus as the byte budget becomes the binding constraint (Figure~\ref{fig:access-sensitivity}). The benefit of spending more of that budget depends on the operator. With a 100\% allowance, expanding access from $33.38\%$ at the default candidate density to full access raises the AVG mean from $52.44$ to $54.33$ and lowers the TIES mean from $50.06$ to $42.82$. On Qwen3-0.6B at $K=8$, the 25\% budget reduces TIES reads and complete time while raising its mean from $42.82$ to $50.58$ over full access.

\textbf{Robustness across selection granularity.}
We match independent and grouped access by expert, tensor, and block length. At the 25\% budget, independent Hash improves the mean over grouped Hash by $0.19$ points for AVG and $0.68$ points for TIES (Table~\ref{tab:access-controls}). Its TIES standard deviation across access seeds is $1.35$ points, compared with $0.54$ for grouped Hash. The paired TIES difference changes sign across seeds, ranging from $-0.90$ to $+2.08$ points. Grouping preserves the full expert context at selected positions and reduces TIES complete time by $26.1$--$27.8\%$ across the same three seeds. We choose grouped selection as the default because, at the same read volume, it combines lower end-to-end TIES time with less variation in benchmark scores across access seeds.
\begin{table}[t]
\centering\footnotesize
\caption{Qwen3-0.6B, $K=8$. Eight-benchmark means and sample standard deviations across three access seeds. Policies within each budget match expert bytes seed by seed.}
\label{tab:access-controls}
\setlength{\tabcolsep}{0pt}
\begin{tabular*}{\columnwidth}{@{\extracolsep{\fill}}lccc@{}}
\toprule
Budget & Policy & AVG & TIES \\
\midrule
5\% & Grouped Hash & 51.84$\pm$0.25 & 51.38$\pm$0.27 \\
5\% & Grouped Norm/byte & 51.88$\pm$0.05 & 51.53$\pm$0.11 \\
\midrule
25\% & Grouped Hash & 52.35$\pm$0.26 & 50.57$\pm$0.54 \\
25\% & Grouped Norm/byte & 51.96$\pm$0.01 & 50.90$\pm$0.32 \\
25\% & Independent Hash & 52.53$\pm$0.18 & 51.25$\pm$1.35 \\
\bottomrule
\end{tabular*}
\end{table}

\textbf{Hash and norm-per-byte selection.}
Hash uses block identifiers. Norm/byte ranks by average delta norm per logical byte. At the 5\% budget, Norm/byte raises AVG and TIES means by $0.03$ and $0.15$ points. At the 25\% budget, it lowers AVG by $0.39$ points and raises TIES by $0.33$ points. The latter average combines a $4.02$-point improvement on GSM8K with a $2.86$-point drop on ARC-Easy. Ranking by norm changes which tasks benefit at equal read volume.

On Qwen3-0.6B at $K=8$, cached Hash and Norm/byte AVG take $15.32$ and $15.59$ seconds under the 5\% budget at matched read volume. The first Norm/byte request takes $26.83$ seconds including scoring (Figure~\ref{fig:policy-costs}). Under the 25\% budget, both cached paths take about $16.8$ seconds. A first Norm/byte request takes $26.05$ seconds, over nine seconds more than its cached counterpart. This gap makes score reuse important when assessing ranking cost. Grouped Hash retains competitive quality at equal read volumes using a shared mask built from catalog metadata.

\section{Conclusion}
\label{sec:conclusion}

We presented MergePipe, a budget-aware data management system for scalable LLM merging. Its catalog-driven planner translates a byte budget into an executable plan over complete expert groups. The engine enforces the plan, materializes a complete checkpoint, and links it to the input versions, operator, and realized reads. Experiments on Qwen and Llama show that planned access can reduce expert I/O and merge time while retaining competitive downstream quality. Reusing compatible operator statistics reduces the cost of repeated merges. A plan exposes its expected read volume before execution, so users can compare expert pools and budget settings before materializing a checkpoint. The recorded lineage lets them inspect and replay a selected merge as new experts become available. Together, budget enforcement and reproducible execution give practitioners control over storage traffic as real-world LLM pipelines scale to larger checkpoints and more specialized experts.

\FloatBarrier
\label{body:lastpage}
\onecolumn
\twocolumn
\raggedbottom
\section*{AI-Generated Content Acknowledgement}
We used OpenAI Codex to improve the clarity and quality of the manuscript and to assist with experimental scripts. The authors are responsible for the theoretical formulation, methodological design, experimental implementation, data analysis, interpretation of the findings, and final manuscript.
\bibliographystyle{IEEEtran}
\bibliography{references}
\end{document}